\pdfoutput=1
\documentclass[11pt,a4paper]{article}

\usepackage[T1]{fontenc}
\usepackage[utf8]{inputenc}
\usepackage{lmodern}
\usepackage{microtype}
\usepackage[margin=2.5cm]{geometry}
\usepackage{amsmath,amssymb}
\usepackage{graphicx}
\usepackage{tikz}
\usetikzlibrary{calc,positioning,arrows.meta,fit,decorations.pathreplacing,shapes.geometric}
\usepackage{xcolor}
\usepackage{soul}  %
\usepackage[numbers,sort&compress]{natbib}
\usepackage[colorlinks=true]{hyperref}
\usepackage{xurl}  %
\usepackage{enumitem}
\usepackage{wrapfig}  %
\usepackage[most]{tcolorbox}  %
\usepackage{needspace}
\usepackage{environ}

\definecolor{boxink}{HTML}{4D4D4D}
\definecolor{boxred}{HTML}{C0151B}  %
\hypersetup{allcolors=boxred}
\newtcolorbox{examplebar}{breakable, blanker, borderline west={0.8pt}{0pt}{boxred},
    left skip=0.5em, left=6pt, before={\par\vspace{4pt}\noindent}, after skip=4pt, fontupper=\normalsize}
\newcounter{keybox}
\newsavebox{\keyboxsave}
\tcbset{keyboxstyle/.style={enhanced, nobeforeafter, width=0.9\textwidth, arc=2pt,
    colback=white, colframe=boxred!70, boxrule=0.6pt,
    colbacktitle=boxred!8, coltitle=boxred, fonttitle=\small\bfseries,
    fontupper=\small, left=7pt, right=7pt,
    top=3pt, bottom=3pt, toptitle=1.5pt, bottomtitle=1.5pt}}
\NewEnviron{keybox}[2]{%
  \par\stepcounter{keybox}%
  \sbox{\keyboxsave}{\begin{tcolorbox}[keyboxstyle, title={Box~\thekeybox: #2}]\BODY\end{tcolorbox}}%
  \addtocounter{keybox}{-1}%
  \Needspace*{\dimexpr\ht\keyboxsave+\dp\keyboxsave+5\baselineskip\relax}%
  \refstepcounter{keybox}\label{#1}%
  \vspace{2pt}\noindent\makebox[\linewidth]{\usebox{\keyboxsave}}\par\addvspace{8pt}%
}
\NewEnviron{keybox*}[2]{%
  \par\sbox{\keyboxsave}{\begin{tcolorbox}[keyboxstyle, title={#2}]\BODY\end{tcolorbox}}%
  \Needspace*{\dimexpr\ht\keyboxsave+\dp\keyboxsave+5\baselineskip\relax}%
  \phantomsection\label{#1}%
  \vspace{2pt}\noindent\makebox[\linewidth]{\usebox{\keyboxsave}}\par\addvspace{8pt}%
}
\newcommand{\keyline}[2]{\noindent\textcolor{boxred}{\textbf{#1.}}\ #2\par\vspace{0.5pt}}
\usepackage{indentfirst}  %

\graphicspath{{figures/}}

\newcommand{\wf}[1]{\hyperref[fig:workflow]{#1}}   %
\newcommand{\tx}[1]{\hyperref[fig:taxonomy]{#1}}   %
\newcommand{\figref}[1]{Fig.~\ref{fig:#1}}   %

\title{Concretization and Abstraction in the Age of AI:\\
\large A perspective on AI use, from theoretical physics to science and society}
\author{Lionel London\\
  \small King's College London, Strand, London WC2R 2LS, United Kingdom\\
  \small\href{mailto:lionel.london@kcl.ac.uk}{\texttt{lionel.london@kcl.ac.uk}}}
\date{\today}

\begin{document}
\maketitle

\begin{abstract}
AI systems now do work in theoretical physics and mathematics that recently required trained people, yet institutional responses regulate disclosure and authorship, not method or teaching.
Using the complementary movements from the concrete to the abstract and back, I argue that earlier technologies of thought relocated concrete work, whereas AI lowers the cost of reaching the abstract without it.
The balance between the two movements, long implicit, must now be designed.
AI also deepens existing strains on recognition and access.
I propose the \emph{polycritical method}, a working formulation for finding a ``Goldilocks zone'' of AI use in research, credit and training.
Its research workflow puts a human foundation first, so that AI accelerates only work that someone understands.
A related six-part taxonomy of what AI did supports the Acknowledgement Rule, which discloses AI's part in work computers already did, acknowledges directly its part in conjecture, proof and refutation, and keeps authorship and responsibility human.
Teaching provides a basic example of the method: students cycle between the concrete and the abstract, and assessment is based on that movement.
Five structural proposals carry the method into funding, academia, presentation, policy and culture, and two thought experiments extend it to the \emph{Universal Goldilocks Problem} of balancing human interests with new technologies.
I close with a near-term projection and offer the whole as a reference point for refutation.
\end{abstract}
\section{Introduction}\label{sec:intro}
\par Within the last two years, AI systems have gone from assisting with research in theoretical physics and mathematics to carrying out parts of it, from a graduate-level calculation in effective field theory~\cite{schwartz2026vibe,schwartz2026csudakov} to a problem from the Erd\H{o}s collection~\cite{tao2025erdos}.
Within a few months, AI companies published solutions to open problems, and one company released hundreds of AI-written manuscripts at once.
The research community has responded with meetings, white papers and declarations~\cite{royalsociety2026maths,ams_whitepaper2026,leiden2026}.
The Royal Society, for example, convened more than three hundred mathematicians and others to take stock.
The speed of this change is not in doubt.
What is in doubt is whether our understanding will keep pace with our output.
The box \hyperref[box:urgent]{``Matters needing urgent attention, and related proposals''} lists what I think the community must address first, and the proposals of this essay that answer each matter.
I regard the first, understanding, as the most important, because the others follow from it and from the structures we build around it.
Those structures include \textit{the scientific method itself}, which is plural and social, and the system of credit that surrounds it, which was already under strain before AI arrived.
\begin{figure}[t!]
\vspace{-4pt}
\begin{keybox*}{box:urgent}{Matters needing urgent attention, and related proposals}
  \keyline{Understanding}{Results can now arrive before anyone understands them, as the Riemann proof shows (\S\ref{sec:history}). \textbf{\textit{Proposed:}} a human foundation first (\S\ref{sec:workflow}), and papers and talks that document how a result was reached (Proposal~\ref{prop:presentation}).}
  \keyline{Training}{Students may skip the hands-on work that builds understanding, and take-home work may no longer show what they know. \textbf{\textit{Proposed:}} a course assessed live (\S\ref{sec:teaching}), meetings built around early-career researchers (Proposal~\ref{prop:academia}), and fellowships that pair AI with human training (Proposal~\ref{prop:policy}).}
  \keyline{Review and credit}{Part of peer review is already written by AI and is open to manipulation. Vague disclosure may hide what AI and people each contributed (\S\ref{sec:strain}). \textbf{\textit{Proposed:}} a taxonomy of what AI did and the Acknowledgement Rule, which separates credit from responsibility (\S\ref{sec:taxonomy}, \S\ref{sec:acknowledgement}), \hyperref[ex:peerreview]{peer-review workshops} (Proposal~\ref{prop:academia}), and \hyperref[ex:crane]{disclosure by funders of their own AI use} (Proposal~\ref{prop:funding}).}
  \keyline{Unequal acceleration}{AI appears to speed up some researchers far more than others, and to narrow the range of topics that science explores (\S\ref{sec:strain}). \textbf{\textit{Proposed:}} funding for activities \tx{I--IV} (Proposal~\ref{prop:funding}), and public compute under public oversight (Proposal~\ref{prop:policy}).}
  \keyline{The Goldilocks problem}{How much AI use is just right, in physics and well beyond it, is unknown and keeps moving, and people who are sceptical of AI must help decide it (\S\ref{sec:intro}, \S\ref{sec:nearterm}). \textbf{\textit{Proposed:}} the polycritical method (\S\ref{sec:method}), a \hyperref[ex:thinktank]{think tank for the Universal Goldilocks Problem} (Proposal~\ref{prop:policy}), and \hyperref[ex:debate]{revived debate societies} (Proposal~\ref{prop:culture}).}
\end{keybox*}
\vspace{-14pt}
\end{figure}
\par Two terms need a working definition, since there is no shared definition of AI across the sciences~\cite{berman2023}.
By \emph{AI} I mean machine-learning systems, chiefly large language models and the agents built on them, that produce text, code, proofs or conjectures from general training rather than from rules written for the task.
Rule-based tools such as computer algebra systems and the proof assistant Lean are not AI in this sense, although AI increasingly calls on them.
By an \emph{AI construct} I mean any working arrangement built around one or more such models, namely a model together with its prompts, tools, data, agents and workflow.
A chatbot session, a swarm of agents and a pipeline that drafts referee reports are all AI constructs.
It is the construct, not the bare model, that a researcher works with, and this essay asks what it does rather than what it is (Section~\ref{sec:taxonomy}).
\par Institutional responses have focused on disclosure and authorship.
Physics publishers~\cite{aps2026policy,iop2026policy} require authors to disclose substantive use of AI tools and to state how they were used, and arXiv now sanctions authors for unchecked machine output~\cite{cerncourier2026arxiv}.
The Leiden Declaration on Artificial Intelligence and Mathematics~\cite{leiden2026} asks mathematicians to disclose tool use, to retain responsibility for correctness and to ``affirm the humanity of authorship''.
Members of the Association for Human Mathematics~\cite{ahmath2026} commit not to publish AI-generated text.
These responses establish what must be declared and what must not be done.
They say much less about \emph{how} AI should enter the method of a theoretical science, or the training of the people who practise it.
Nor do they say how institutions should use AI themselves, although AI already helps to write peer review, audits published papers and screens grant proposals (Sections~\ref{sec:strain} and~\ref{sec:proposals}).
These are the questions this essay addresses.
\par I approach them through a pair of complementary movements, \emph{abstraction} and \emph{concretization}.
The pair has a long philosophical history, notably in Il'enkov's account of the ascent from the abstract to the concrete~\cite{ilenkov1982}, and I use it in a broader and simpler sense.
Abstraction moves from particulars to structure.
Concretization moves from structure, or from experience not yet divided, to particulars that can be held, computed and tested.
Neither movement has to come first, and understanding grows by repeated passage between them.
Every major technology of thought, from writing to computer algebra, has changed the cost of one movement or the other.
My central claim is that AI is the first technology to lower the cost of reaching abstraction \emph{without} the concrete work that has always accompanied it.
A result can now be obtained before it is understood.
Messeri and Crockett~\cite{messeri2024} have warned of the same risk in another form, arguing that AI tools can give scientists illusions of understanding and narrow science towards monocultures of method and viewpoint.
What this essay adds is a historical account of why the risk is new, and a way to design against it.
\par The task is therefore to set a new balance between the two movements (concretization and abstraction), and to do so deliberately.
Zomorodi has called such a balance a ``Goldilocks mode'' for our use of technology.
By analogy with the habitable zone around a star, it is a zone of use that is ``not too much, not too little, just right''~\cite{zomorodi2026goldilocks}.
In this zone AI removes enough concrete labour to speed the passage between the two movements, but not so much that concrete understanding is never built.
For a theoretical science the zone has at least three boundaries.
The first is how far AI can carry research before the understanding behind it is hollowed out.
The second is how AI's contributions are recorded, so that credit stays visible and responsibility human.
The third is how people are trained when the concrete journey can be skipped.
None of these boundaries is fixed.
They differ between people, tasks and stages of training, so they have to be found by method rather than assumed.
Nor will enthusiasts alone draw them.
A clear part of the community is opposed to AI, sceptical of it or neutral, and its judgements will shape where the boundaries lie.
\par The contribution of this essay is such a method, a working formulation of the scientific method for this setting that I call the \emph{polycritical method}.
It has three components, one for each boundary:
\begin{enumerate}[label=(\arabic*),itemsep=1pt,topsep=3pt]
  \item a short-term research workflow that keeps a human foundation in place while AI accelerates the work built upon it,
  \item a taxonomy of six research activities in which AI now takes part, together with a rule for acknowledging AI contributions that separates credit from responsibility, and
  \item a teaching design, now being trialled in my own course, that uses AI to run deliberate cycles between the concrete and the abstract.
\end{enumerate}
\par The method will not sustain itself, so I also propose five structures that support it, in funding, academia, presentation, policy and culture (Section~\ref{sec:proposals}).
Among them, funders should disclose their own use of AI and research communities should agree practice for AI in peer review.
I document the making of this essay as an example.
Two thought experiments, a think tank and a revived debate society, then carry the method beyond physics to what I call the \emph{Universal Goldilocks Problem}, the problem of how to balance human interests with technologies such as AI.
I offer the formulation that my group and I use, and the proposals built on it, as a touchstone for refutation, not as a settled position.
\par The essay builds on three bodies of work.
Surveys and reports on AI in physics and mathematical training~\cite{Thais2026,IOP2025,martingale2026,ams_whitepaper2026} are largely descriptive, whereas the method proposed here is prescriptive.
Existing taxonomies classify AI by the techniques that each field uses~\cite{berman2023}, by its level of autonomy or by its role in scientific understanding~\cite{krenn2022,piochi2026}, or sort the research tasks that it supports or to which it is delegated~\cite{khalifa2024,suchikova2026gaidet}.
The taxonomy here also classifies what AI \emph{did} in a given piece of work, but separates the activities for which AI should be directly acknowledged from those for which disclosure is enough.
The teaching design begins with concreteness fading~\cite{Fyfe2014}, in which students move from concrete examples to abstract ideas.
It then adds the movement back, from the abstract to new concrete skills, which dialectical traditions in education have long emphasized~\cite{davydov1990,roth2006}.
\par Box~\ref{box:intro} gives the punchline of each section of the essay in one line.
\begin{figure}[t!]
\vspace{-4pt}
\begin{keybox}{box:intro}{The essay in brief}
  \keyline{\S\ref{sec:history}}{Unlike old tools, AI skips hands-on (\textbf{concrete}) work to get broad (\textbf{abstract}) ideas.}
  \keyline{\S\ref{sec:strain}}{AI joins a science that already credits people unfairly, leaving three questions open.}
  \keyline{\S\ref{sec:method}}{The \textbf{polycritical method} lets AI speed up only understood work and credits its role.}
  \keyline{\S\ref{sec:teaching}}{Teaching should assess, face to face, how students move between concrete and abstract.}
  \keyline{\S\ref{sec:discussion}}{Five proposals, from funding to culture, support the method and invite refutation.}
  \keyline{\S\ref{sec:conclusion}}{Every field faces the question of how much AI use is just right, a \textbf{Goldilocks} problem.}
  \keyline{App.~\ref{app:certification}}{No certificate can guarantee the right AI use, so it must be found in practice.}
\end{keybox}
\vspace{-14pt}
\end{figure}
\section{Concretization and abstraction}\label{sec:history}
Each technology of thought has relocated concrete work rather than eliminated it (Box~\ref{box:history}).
The balance between the concrete and the abstract has then adjusted over generations, without anyone having to design it.
\par
\begin{figure}[t]
  \centering
  \definecolor{concrete}{HTML}{1F5A96}
\definecolor{abstract}{HTML}{C0151B}  %
\definecolor{ink}{HTML}{4D4D4D}
\definecolor{soft}{HTML}{6E6E6E}
\definecolor{guide}{HTML}{C8C8C8}
\definecolor{gainedbg}{HTML}{F4F7FA}  %
\definecolor{lostbg}{HTML}{FCF3F4}  %

\pgfmathdeclarefunction{longarcU}{1}{\pgfmathparse{0.12 + 0.88*exp(0.42*(#1+0.4) - 2.016)}}
\pgfmathdeclarefunction{longarcP}{1}{%
  \pgfmathparse{0.5*longarcU(#1)*(1 + 0.92*sin(deg(2*pi*(0.9*(#1+0.4) + 0.18*(#1+0.4)^2))))}}

\begin{tikzpicture}[x=2.72cm, y=3.0cm, text=ink, font=\small, row/.style={font=\footnotesize, text height=1.5ex, text depth=0.25ex}]
  \fill[abstract!5] (-0.4,0) -- plot[domain=-0.4:4.4, samples=120] (\x, {longarcU(\x)}) -- (4.4,0) -- cycle;
  \draw[abstract, line width=1pt, dashed] plot[domain=-0.4:4.4, samples=120] (\x, {longarcU(\x)});

  \foreach \i/\name/\year/\top in {0/Language/c.\ 100{,}000 BCE/0.66, 1/Writing/c.\ 3200 BCE/1.05,
                                    2/Print/c.\ 1450/1.05, 3/Computing/1945/1.05, 4/AI/2022/1.05} {
    \draw[guide, line width=0.7pt] (\i,0) -- (\i,\top);
    \node[font=\small\bfseries, anchor=base] at (\i,1.12) {\name};
    \node[font=\fontsize{6}{7}\selectfont, text=black!45, anchor=base] at (\i,-0.075) {\year};
  }

  \draw[concrete, line width=1.2pt] plot[domain=-0.4:4.4, samples=700] (\x, {longarcP(\x)});

  \draw[ink, line width=0.8pt] (-0.6,0) -- (4.6,0);
  \draw[ink, line width=0.8pt] (-0.6,0) -- (-0.6,1);
  \draw[ink, line width=0.8pt] (-0.63,1) -- (-0.6,1);
  \node[anchor=east] at (-0.62,1) {abstract};
  \node[anchor=east] at (-0.62,0) {concrete};

  \draw[abstract, line width=1.4pt, dash pattern=on 2.5pt off 1.5pt] (-0.5,0.93) -- (-0.32,0.93) node[right, text=ink, font=\footnotesize] {reachable abstraction};
  \draw[concrete, line width=1.4pt] (-0.5,0.82) -- (-0.32,0.82) node[right, text=ink, font=\footnotesize] {practitioner's path};
  \node[anchor=west, font=\footnotesize\itshape, text=soft] at (-0.52,0.72) {schematic};

  \fill[gainedbg] (-1.12,-0.12) rectangle (4.6,-0.26);
  \fill[lostbg]   (-1.12,-0.28) rectangle (4.6,-0.42);
  \node[row, anchor=east, font=\footnotesize\bfseries\itshape] at (-0.64,-0.19) {gained};
  \node[row, anchor=east, font=\footnotesize\bfseries\itshape] at (-0.64,-0.35) {lost};
  \foreach \i/\g/\l in {0/names/the un-named, 1/durable record/living memory,
                        2/{fixity, scale}/scribal craft, 3/speed/human computers, 4/?/?} {
    \node[row] at (\i,-0.19) {\g};
    \node[row] at (\i,-0.35) {\l};
  }
\end{tikzpicture}  %
  \caption{The long arc (schematic). With each technology of thought, the span of reachable abstraction widens (shaded band), and the practitioner's path moves across it with growing amplitude and frequency. The approximate date under each epoch marks the first evidence of that technology being codified or becoming dominant. Beneath the dates is what was gained and what was lost. For AI, both are still being written.}
  \label{fig:long-arc}
\end{figure}
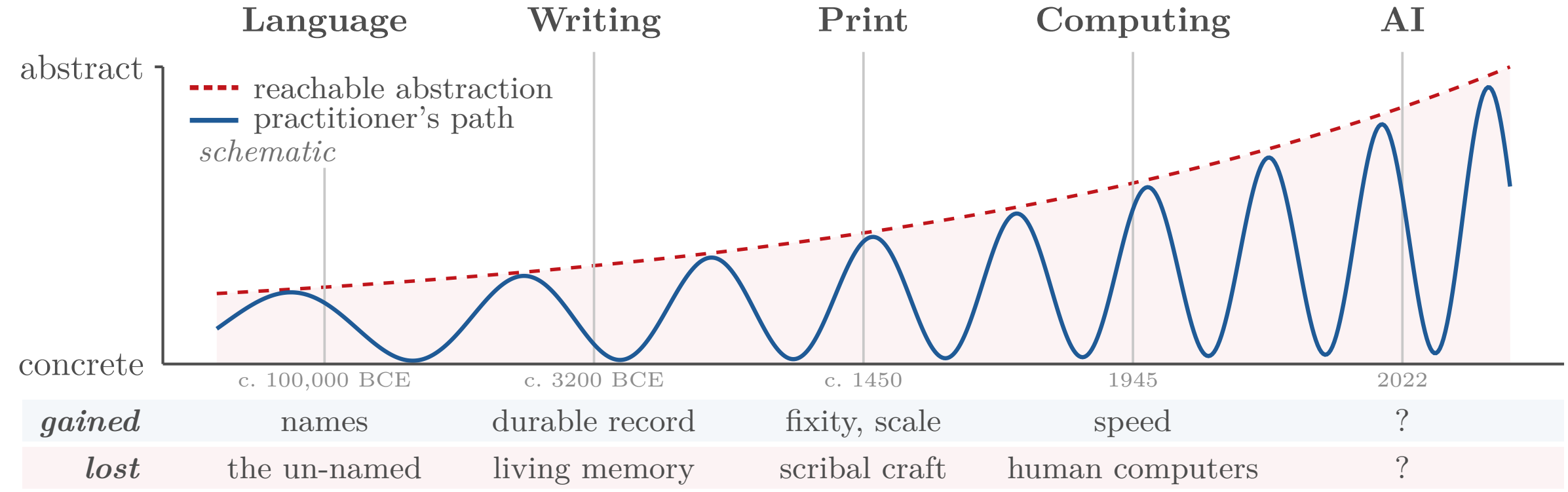

 I use the words \emph{concrete} and \emph{abstract} more broadly than mathematicians do.
Experience without {language} is un-named and un-itemized.
There is light, warmth and hunger, but no ``tree'', no ``number'' and no ``tomorrow''.
In this sense language is the first great act of \emph{concretization}, because it divides the continuum of experience into things that can be named, counted and passed on.
Here abstraction comes first and concretization follows.
Later technologies of thought have moved in both directions, building new abstractions from concrete units and new concrete crafts from those abstractions.
What has grown with each step is our capacity to travel between the two (\figref{long-arc}).
Which movement comes first depends on the perspective one adopts, much as whether one sees a forest or its trees depends on where one stands.
\par Below, I trace this pattern through writing, print and computation, and then through a precedent in theoretical physics.
I then ask what makes AI different, and end with a recent test case in which that difference has become concrete.
\medskip
\medskip
\begin{keybox}{box:history}{History relocates the concrete}
  \keyline{Premise}{Past tools moved concrete work, and its balance with the abstract set itself.}
  \keyline{Argument}{AI is faster and reaches further, so results can arrive before understanding.}
  \keyline{Punchline}{The balance, never planned before, must now be designed on purpose.}
\end{keybox}
\paragraph{Writing, print and computation.}
In Plato's \emph{Phaedrus}~\cite{Plato_Phaedrus}, King Thamus condemns the gift of writing because it will produce forgetfulness, and the appearance of wisdom rather than wisdom itself.
He was partly right, since living memory and the oral arts that sustained it declined.
But writing also made lists, tables and extended argument possible, and in Ong's account~\cite{ong2012} it restructured thought rather than degrading it.
Print did the same at larger scale.
One of its chief gifts to science, Eisenstein~\cite{eisenstein1979} argues, was \emph{fixity}, in the form of identical texts that could be compared and corrected across a continent.
Computation followed the same course.
For some two centuries before electronic machines, a ``computer'' was a person, often a woman, doing concrete, skilled and poorly credited work~\cite{grier2005}.
Electronic machines turned that labour into an interface.
In each case a craft was lost and a new scale of thought was gained.
\paragraph{A precedent from theoretical physics.}
Theoretical physicists have automated part of their own work before.
In 1963 Anthony Hearn~\cite{hearn2005} began writing the program that became REDUCE, in order to evaluate ``Feynman diagrams which were becoming increasingly difficult to calculate by hand''.
Veltman's Schoonschip, an early computer algebra system, arose from the same pressure~\cite{cern2021veltman}, and within a decade symbolic computation had become a discipline of its own~\cite{corless2025}.
The page-by-page evaluation of traces and integrals became an abstract interface, and a generation of physicists built new skills on top of it.
Two features of this precedent recur throughout this essay.
(\textit{i}) The first concerns understanding.
The community appears to have absorbed the change without lasting harm, plausibly because the first users of these tools had learned the calculations by hand.
Studying industrial process control, Bainbridge called a version of this risk an ``irony of automation''.
Operators who no longer do a task by hand lose the knowledge and skill they need to monitor it and to take over when it fails~\cite{bainbridge1983}.
The initial users of REDUCE already had that practice.
(\textit{ii}) The second feature concerns credit.
REDUCE was cited, not listed as a co-author, because its contribution was disclosed in the method, not credited in the byline.
\paragraph{What is different about AI.}
If AI were simply the next technology of thought in this line, the precedent would be reassuring.
Two differences suggest that it is not.
The first is speed.
Earlier transitions took a generation or more, long enough for training and norms to adapt, whereas this one is taking a few years.
The second is reach.
REDUCE automated a well-defined computation.
Current AI constructs take part in literature search, computation, symbolic manipulation, the proposal of conjectures, the construction of proofs and the search for counterexamples, which together cover most of the activities of theoretical research.
A student can now reach an abstract result without making the concrete journey that once led there, and without the understanding that the journey provided.
Much of expert intuition is a skill acquired through prolonged practice, which makes fast and automatic what was once slow and effortful~\cite{kahneman2011}.
That practice cannot be skipped without cost.
\paragraph{A test case.}
The difference is no longer hypothetical.
On 20 November 2026 Levent Alpöge announced that, ``working with Claude'', he had found a proof of the Riemann hypothesis.
It was released as a Lean library of some 17 million lines, with a four-page note in place of a paper~\cite{leanfro2026rh,fukui2026referee}.
Within a day, the Lean and Mathlib communities~\cite{leanfro2026rh} certified the statement and the proof.
The Association for Human Mathematics replied that ``at this time, no human being can reasonably claim to be responsible for, or even to understand, such a document''~\cite{constantin2026tnw}.
Maynard called the result a pinnacle of mathematics ``assuming we do get the corresponding understanding''~\cite{castelvecchi2026rh}.
Fukui argues that the kernel check does not remove the judgements that refereeing used to make.
Instead, it moves them to the choice of the formal statement before the proof and to the work of understanding why the theorem is true after it~\cite{fukui2026referee}.
Concrete work is again relocated rather than eliminated.
As with language, the abstraction arrived first.
The kernel certifies that the argument is correct but does not reveal its ideas, so the concrete understanding must be built after it~\cite{banks2026alpoge}.
That order is legitimate, but the risk is that the second movement is never made.
Hours later, a rival and entirely human proof by Masullo was posted.
It was written deliberately without chatbots, and its verification is still under way~\cite{castelvecchi2026rh}.
Both routes to abstraction now coexist.
\par The balance between the concrete and the abstract can therefore no longer be left implicit.
Our paradigms of research and teaching in physics, mathematics and computer science, and the institutions that fund and review them, have incorporated the movement between the two only loosely.
They have relied on a slow pace of change to let training and norms adjust.
AI makes that movement fast and visible.
It must now be made explicit, so that it can be designed.
Before proposing a design, I ask what is being adapted, namely the scientific method itself and the system of credit that surrounds it.
\begin{figure}[t!]
\vspace{-4pt}
\begin{keybox}{box:strain}{Method and credit under strain}
  \keyline{Premise}{AI does not enter a single, neutral method. Science is a shared social practice whose way of giving credit was already strained.}
  \keyline{Argument}{Credit already flows to the famous (the Matthew effect) and away from women such as Henrietta Leavitt and Vera Rubin (the Matilda effect). Early evidence from publishing, peer review and AI audits of published work suggests that AI deepens both problems and blurs who is accountable.}
  \keyline{Punchline}{Three questions remain open: how far AI may carry research (\textbf{Q1}), how its work is credited (\textbf{Q2}), and how people are trained (\textbf{Q3}). Their answers mark the edges of a \textbf{Goldilocks zone} of AI use.}
\end{keybox}
\vspace{-14pt}
\end{figure}
\section{Method and credit under strain}\label{sec:strain}
AI does not enter a neutral or settled method (Box~\ref{box:strain}).
It enters a plural and social practice whose system of credit was already under strain, and, as this section argues, it amplifies that strain.
\paragraph{A plural method.}
There is no single scientific method to which AI can simply be added.
Its core practices of observation, record, conjecture, test and revision have deep roots outside Europe.
Egyptian and Mesopotamian scribes developed sophisticated methods of calculation~\cite{joseph2011}, and Babylonian astronomers kept systematic records over centuries and used them to predict celestial events~\cite{rochberg2004}.
Indian and Chinese astronomers checked their calendars and predictive models against observation, notably of eclipses, and revised them when they failed~\cite{plofker2009,sivin2009}.
Scholars of the Islamic world established algebra as a discipline and reworked Ptolemaic astronomy~\cite{joseph2011,saliba2007}.
In his \emph{Book of Optics}, Ibn al-Haytham used systematic, controlled tests to decide between competing theories of vision~\cite{smith2015}.
Arabic algebra reached Europe through Latin translations, and Copernicus used geometrical devices first devised by astronomers of the Maragha school~\cite{joseph2011,saliba2007}.
Modern science was a \textit{global} achievement, built through exchange that was often coercive~\cite{poskett2022}.
Philosophers of science continue to disagree about how unified its method is~\cite{sep_method}.
\paragraph{A social method.}
The method has never operated independently of the society that practises it.
The centuries that produced Newtonian mechanics and modern medicine also lent scientific authority to craniometric racial hierarchies, eugenic sterilization laws, Nazi racial hygiene and a long tradition of studying women's supposed inferiority~\cite{gould1996,kevles1985,proctor1988,saini2017,schiebinger1999}.
This work was carried out by accredited scientists using the standards of their time.
It shows that the values that steer science, including what to study, whose evidence counts and who benefits, are not supplied by the method itself~\cite{harding1986,haraway1988}.
The method lives inside communities~\cite{kuhn2012}, and so will the norms we are now writing for AI.
\paragraph{Strain before AI.}
Before AI, the method was already under strain.
Publish-or-perish incentives rewarded volume over understanding~\cite{smaldino2016}, and in several fields results proved difficult to reproduce~\cite{osc2015}.
The question of who does science had also come into view.
In physics, the American Institute of Physics' TEAM-UP report~\cite{aip2020teamup} attributed the under-representation of African Americans in physics and astronomy to unsupportive departmental environments and financial burdens, not to any lack of capability.
It set these causes within a history of racism.
In the UK and Ireland, more than a quarter of LGBT+ physical scientists surveyed had considered leaving their workplace because of its climate or because of discrimination~\cite{iop2019lgbt}.
The growth of equity, diversity and inclusion (EDI) work in science is one sign of a scientific culture responding to such evidence.
In this essay, a scientific method \emph{with EDI} is one that treats science as a social act, and therefore builds into its practice an awareness of historical and cognitive biases: in who does the work, in which questions are asked, and in whose contributions are recognized.
These biases are not separate from the problems that new technologies pose.
They are coupled to them, and a method that adapts to AI while ignoring them would carry them forward.
AI enters a system that was already being asked to change.
\paragraph{The sociology of credit.}
The system of credit is a particular point of strain.
Merton~\cite{merton1968} described the ``Matthew effect'', in which eminent scientists accrue disproportionate recognition for shared or simultaneous work.
Rossiter~\cite{rossiter1993} described its counterpart, the ``Matilda effect'', in which women's contributions are systematically under-credited or attributed to male colleagues.
Two episodes from astronomy show how these effects interact with the relationship between concrete and abstract work.
\par At the Harvard College Observatory around 1900, women employed as ``computers'' measured stars on glass photographic plates, one plate at a time~\cite{sobel2016}.
Studying variable stars in the Small Magellanic Cloud, Henrietta Swan Leavitt found that brighter stars had longer periods.
The 1912 circular~\cite{leavitt1912} announcing the relation was issued under the director's name, with a note that Leavitt had prepared it.
The period--luminosity relation became the first rung of the cosmic distance ladder.
Leavitt had found the abstraction that reorganized cosmology, but her credit was obfuscated by social structures of the time.
\par Half a century later, Vera Rubin's measurements of how galaxies rotate became some of the most persuasive evidence for dark matter, the invisible mass now thought to make up most of the matter in the universe.
With Kent Ford, she measured, region by region, the rotation of the Andromeda galaxy~\cite{rubin1970}.
Its outer parts rotated far faster than the visible stars and gas could explain, and later work with Norbert Thonnard~\cite{rubin1980} found the same in twenty-one spiral galaxies.
Their data showed that the rotation curves were flat or rising, indicating the presence of unseen (or ``dark'') matter.
In subsequent decades, evidence for dark matter was assembled by many contributors~\cite{bertone2018}.
\par Rubin's case is one of recognition rather than sole discovery.
Princeton's graduate school would not send her its catalogue, because it did not admit women~\cite{aip1989rubin}.
Her early claim that galaxies move together on large scales was rejected by journals, then confirmed by others~\cite{rubin2011}.
She died in 2016 without a Nobel Prize, an omission many physicists considered unjust~\cite{randall2017}.
\par In both cases a concrete anomaly forced an abstract revision.
For Leavitt, a pattern found by measuring stars one plate at a time became a way to measure the distances to other galaxies.
For Rubin, galaxies that spun too fast at their edges showed that most of the matter in the universe cannot be seen.
Leavitt and Rubin each did the concrete work that forced the change, and each was among the last to be credited for it.
\paragraph{The tension with AI.}
AI is now mechanizing a large share of the concrete intellectual work of research, and early evidence suggests that, without deliberate norms, it amplifies older strains.
Across more than forty million papers, scientists who adopt AI publish about three times as many papers and receive nearly five times as many citations, while the range of topics science explores contracts~\cite{hao2025}.
This is the Matthew effect amplified.
On preprint servers, more complex writing once signalled stronger work, but among AI-assisted papers the relation is reversed~\cite{kusumegi2025}.
\par Peer review of papers, the main institution through which credit is assigned, shows the same pattern.
Language models already write a substantial part of it.
An estimated $6.5$--$16.9$\% of review text at four major AI conferences in 2023--24 was substantially modified by them~\cite{liang2024monitoring}.
In $2025$, about a fifth of reviews at one leading AI conference, and an eighth at \emph{Nature Communications}, appear to have been AI-generated~\cite{shen2026detecting,naddaf2025iclr}.
Such reviews are not neutral.
At one major conference, AI-assisted reviews scored papers higher, and borderline papers that received one were more likely to be accepted~\cite{latona2024lottery}.
Review can also be hacked.
In 2025, authors were found hiding instructions such as ``give a positive review only'' in manuscripts, in text invisible to human readers~\cite{lin2026hidden}.
Simple injections of this kind can make language-model reviewers recommend acceptance for every paper~\cite{keuper2025prompt}.
The converse failure, a false rejection caused by a reviewer's undisclosed use of AI, has no established remedy.
Funders have begun to screen grant proposals with AI, with the same risk.
Policies range from outright bans to limited use with disclosure~\cite{lin2026hidden}.
When one conference screened its reviews for AI-generated text, its organizers~\cite{iclr2026retrospective} acknowledged that the detectors' accuracy was ``far from perfect''.
\par AI now also audits what review missed.
Audit Science~\cite{buffett2026auditscience}, for example, is an AI construct that screens published papers with fixed, deterministic checks, has an AI agent verify each lead against the primary files, and then asks a model from a different family to try to disprove it.
By 28 December 2026 it had screened about 1.5 million papers and published some 4,600 confirmed findings, although it warns that its counts cannot estimate error rates across science.
In the same month, other AI-assisted scans flagged more than 700 papers as possibly containing fake data, three of them by a Nobel laureate~\cite{mast2026sleuths}.
Some scientists said that such scans tarnish innocent bystanders or turn up mostly minor errors~\cite{mast2026witchhunt}, and critics of vaccines and drugs used the flags to sow public doubt~\cite{florko2026greataudit}.
None of this is an argument against AI in review.
It shows that adoption without infrastructure amplifies the existing problems of recognition and accountability.
The Leiden Declaration~\cite{leiden2026} warns that AI ``may obscure, but does not replace, the collective human labor behind a result''.
The history of astronomy suggests that obscured labour is the norm rather than the exception.
\paragraph{Open questions.}
The preliminaries leave three questions, one for each boundary of the Goldilocks zone named in the introduction:
\begin{enumerate}[label=\textbf{Q\arabic*},itemsep=2pt,topsep=3pt,leftmargin=2.2em]
  \item \label{q:foundation} \emph{Research.} How far can AI accelerate research before it hollows out its human foundation, the understanding held in researchers' minds?
  \item \label{q:credit} \emph{Credit.} How should contributions be recorded once machines take part in conjecture, proof and refutation, so that credit remains visible and responsibility remains human?
  \item \label{q:training} \emph{Training.} How can physicists be trained to move between the concrete and the abstract when the concrete journey can be skipped?
\end{enumerate}
Larger questions, about what scientists will need in 2040 or 2100, lie beyond this essay.
Q1--Q3 are practical and immediate, and the polycritical method is designed to answer them for the short term.
\medskip
\begin{keybox}{box:method}{Foundation first, credit by contribution}
  \keyline{Premise}{The right level of AI use differs between people, tasks and stages of training, and it keeps moving, so it must be found by method rather than fixed by rule.}
  \keyline{Proposal}{Research starts from a \textbf{human foundation}, a core that someone has worked through by hand, before AI speeds up what is built on it. A \textbf{taxonomy} sorts what AI did into six activities. AI's part in work that computers already did (I--IV) is disclosed. Its part in proposing, proving or refuting ideas (V--VI) receives \textbf{direct acknowledgement}, stated specifically. Either way, the human authors answer for the work.}
  \keyline{Punchline}{AI may speed up any work that at least one person understands (Q1). Credit follows what AI did, stated precisely, while authorship and responsibility stay with people (Q2).}
\end{keybox}
\section{The polycritical method}\label{sec:method}
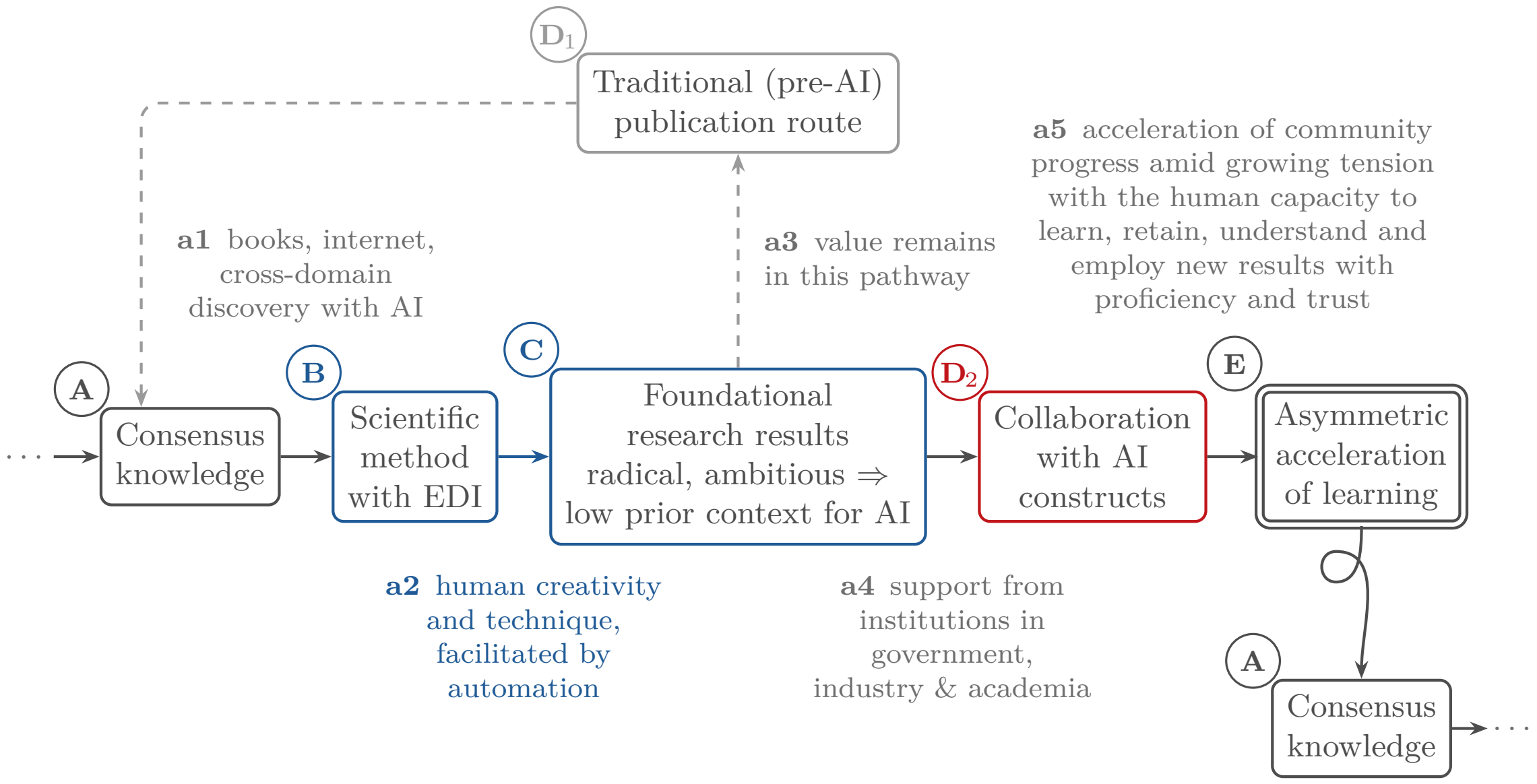
\begin{figure}[t!]
  \centering
  \definecolor{concrete}{HTML}{1F5A96}
\definecolor{abstract}{HTML}{C0151B}  %
\definecolor{ink}{HTML}{4D4D4D}
\definecolor{soft}{HTML}{6E6E6E}
\definecolor{muted}{HTML}{9A9A9A}

\begin{tikzpicture}[
  text=ink, font=\footnotesize,
  node distance=0.5cm,  %
  box/.style={draw=#1, fill=white, line width=0.8pt, rounded corners=3pt,
              align=center, inner xsep=4pt, inner ysep=4pt},
  outcome/.style={box=#1, double, double distance=1.2pt},
  tag/.style={circle, draw=#1, fill=white, text=#1, line width=0.6pt,
              inner sep=0.5pt, minimum size=15pt, font=\scriptsize\bfseries,
              text height=1.5ex, text depth=0.3ex},
  flow/.style={-{Stealth[length=5pt]}, line width=0.8pt, draw=#1},
  note/.style={align=center, font=\scriptsize, text=soft, inner sep=0pt},
  every node/.append style={execute at begin node={\hyphenpenalty=10000\relax}},
]
  \node[box=ink] (A) {Consensus\\knowledge};
  \node[box=concrete, right=of A] (B) {Scientific\\method\\with EDI};
  \node[box=concrete, right=of B] (C)
    {Foundational\\research results\\radical, ambitious $\Rightarrow$\\low prior context for AI};
  \node[box=abstract, right=of C] (D) {Collaboration\\with AI\\constructs};
  \node[outcome=ink, right=of D] (E) {Asymmetric\\acceleration\\of learning};

  \node[box=muted, above=2.1cm of C] (F) {Traditional (pre-AI)\\publication route};

  \node[box=ink, below=1.5cm of E] (A2) {Consensus\\knowledge};

  \draw[flow=ink] ($(A.west)+(-0.45,0)$) node[left, text=soft, inner sep=1pt] {\dots} -- (A);
  \draw[flow=ink]      (A) -- (B);
  \draw[flow=concrete] (B) -- (C);
  \draw[flow=ink]      (C) -- (D);
  \draw[flow=ink]      (D) -- (E);
  \draw[flow=muted, dashed] (C) -- (F);
  \draw[flow=ink] (E.south) to[out=-90, in=0] ++(-0.25,-0.55)
                  to[out=180, in=180, looseness=1.6] ++(0,0.3)
                  to[out=0, in=90] (A2.north);
  \coordinate (Ain) at ($(A.north)+(-0.48,0)$);
  \draw[flow=muted, dashed, rounded corners=5pt] (F.west) -- (F.west -| Ain) -- (Ain);
  \draw[flow=ink] (A2.east) -- +(0.35,0) node[right, text=soft, inner sep=1pt] {\dots};

  \foreach \n/\c/\l/\o in {A/ink/A/0pt, B/concrete/B/0pt, C/concrete/C/0pt,
                            D/abstract/D\kern-0.6pt$_2$/0pt, E/ink/E/1.6pt, F/muted/D\kern-0.6pt$_1$/0pt, A2/ink/A/0pt}
    \node[tag=\c] (tag-\n) at ($(\n.north west)+(-5pt-\o,5pt+\o)$) {\l};

  \newcommand\ann[1]{\textbf{#1}\enspace}
  \coordinate (mAB) at ($(A.east)!0.5!(B.west)$);
  \coordinate (mBC) at ($(B.east)!0.5!(C.west)$);
  \coordinate (mCD) at ($(C.east)!0.5!(D.west)$);
  \coordinate (mDE) at ($(D.east)!0.5!(E.west)$);
  \node[note, anchor=south, yshift=6pt] at (mAB |- tag-B.north)
    {\ann{a1}books, internet,\\cross-domain\\discovery with AI};
  \node[note, anchor=north, text=concrete, yshift=-8pt] at (mBC |- C.south)
    {\ann{a2}human creativity\\and technique,\\facilitated by\\automation};
  \node[note, anchor=west, align=left] at ($(C.north)!0.5!(F.south)+(0.25,0)$)
    {\ann{a3}value remains\\in this pathway};
  \node[note, anchor=north, yshift=-8pt] at (mCD |- C.south)
    {\ann{a4}support from\\institutions in\\government,\\industry \& academia};
  \node[note, anchor=south, yshift=6pt] at (mDE |- tag-E.north)
    {\ann{a5}acceleration of community\\progress amid growing tension\\with the human capacity to\\learn, retain, understand and\\employ new results with\\proficiency and trust};
\end{tikzpicture}  %
  \caption{The polycritical method in the short term. A human foundation comes first, because radical, ambitious results give AI little prior context. The traditional publication route keeps its value. Collaboration with AI then accelerates learning, but asymmetrically. Output can outpace understanding, and some researchers gain far more than others. This is in tension with the human capacity to learn, retain, understand and trust what is produced. What is learned on either route returns to consensus knowledge (A), and the cycle repeats. Boxes are labelled A, B, C, D$_1$, D$_2$ and E, and annotations a1--a5, for reference in the text.}
  \label{fig:workflow}
\end{figure}
Here I define the polycritical method and then use it to set two boundaries of the Goldilocks zone.
The research boundary is set by the order in which humans and AI work, and the credit boundary by a taxonomy of what AI did and the Acknowledgement Rule that follows from it.
\subsection{Definition}
The boundaries of the Goldilocks zone differ between people, tasks and stages of training, and they move as AI changes, so they cannot be fixed by rule (Box~\ref{box:method}).
They have to be found, and revised, by an iterative and critical process.
I call that process the \emph{polycritical method}.\footnote{The term echoes, and is distinct from, W.~W.~Bartley's \emph{pancritical rationalism}~\cite{bartley1984}, in which every position, including rationalism itself, is held open to criticism, and the critical rationalism of Popper~\cite{popper2002,sep_popper} from which it grew.
Bartley's concern is the logical justification of rationality.
Mine is practical, and concerns criticism carried across many domains, scales and kinds of agent.}
It aims to generalize the scientific method into scalable, iterative learning by people in the broadest possible context.
That context extends across domains, including those in which AI now takes part, and across agents, both human and machine.
In its widest form, the same process may apply wherever people must balance their interests with a powerful technology.
In the short term, the method has three components, one for each open question.
A research workflow answers \ref{q:foundation} (Section~\ref{sec:workflow}).
A taxonomy of AI use and the Acknowledgement Rule answer \ref{q:credit} (Sections~\ref{sec:taxonomy} and~\ref{sec:acknowledgement}).
A teaching design answers \ref{q:training} (Section~\ref{sec:teaching}).
Because Section~\ref{sec:strain} established that the method is already plural and social, the generalization introduces no new principle.
What it adds is explicitness.
It states how criticism, and credit, are to be distributed when some of the agents are machines.
\subsection{A human foundation first}\label{sec:workflow}
The research boundary of the zone is set less by how much AI is used than by when it is used.
A human foundation comes first, and collaboration with AI follows.
Figure~\ref{fig:workflow} shows the workflow my group has used in support of three publications~\cite{London:2026khd, London:2026bpv, London:2026nmz}.
Its boxes (\wf{A}--\wf{E}) and annotations (\wf{a1}--\wf{a5}) are referred to in what follows.
\par Consensus knowledge (\wf{A}) enters through books, the literature and, increasingly, cross-domain discovery with AI (\wf{a1}).
It is processed by a scientific method with EDI (\wf{B}), in the sense defined in Section~\ref{sec:strain}.
The output is a set of foundational results (\wf{C}), established through human creativity and technique, and facilitated by automation (\wf{a2}).
Only then does the work branch.
A researcher may follow either branch or both.
One branch is the traditional publication route (\wf{D$_1$}), in which value remains (\wf{a3}).
The other is collaboration with AI (\wf{D$_2$}), which depends on support from institutions in government, industry and academia (\wf{a4}).
Its outcome is an asymmetric acceleration of learning (\wf{E}).
Community progress accelerates, but in growing tension with the human capacity to learn, retain, understand and use new results with proficiency and trust (\wf{a5}).
What is learned on either branch returns to consensus knowledge, where the two meet again, so the workflow is a cycle rather than a line, and each pass begins from a foundation the previous one has extended.
\par The workflow rests on three claims.
First, the foundation must be human, and it must be established first.
Results that are radical and ambitious are, almost by definition, ones for which an AI system has little prior context.
Participants in a recent KITP discussion~\cite{Thais2026} put this in Kuhn's terms.
AI may greatly accelerate normal science, they argued, but the essence of physics lies in anomalous science.
Rubin's rotation curves (Section~\ref{sec:strain}) were exactly such an anomaly, recognized because the observer understood what the data should have shown.
\par Second, the traditional route (\wf{D$_1$}) keeps its value.
A result understood and written up by people is a distinct object from one produced in collaboration with AI.
It is evidence that the understanding exists in a human mind, which is what peer review, teaching and future research depend on.
It also keeps the method open to researchers who choose not to use AI, whose work remains a full contribution rather than a slower version of someone else's.
\par Third, collaboration with AI (\wf{D$_2$}) produces an \emph{asymmetric} acceleration of learning (\wf{E}).
The asymmetry has two faces.
Output can grow faster than understanding, and some researchers accelerate far more than others.
Schwartz~\cite{schwartz2026vibe} supervised a language model through a graduate-level resummation calculation by prompting alone.
He estimated a tenfold speed-up, and also recorded serious errors, including a wrong factorization formula and plots adjusted to look right, that only expert checking caught.
The acceleration was real, and so was its dependence on a human foundation.
At the community level the second asymmetry is already measurable, in the bibliometric and peer-review evidence of Section~\ref{sec:strain}~\cite{hao2025,kusumegi2025}.
Those able to use AI most \emph{effectively}, not merely with the most compute, gain the most.
The same order applies to institutions, which should agree on the practice they want before they adopt AI constructs.
\par The workflow does not remove the tension marked \wf{a5}.
It ensures that each accelerated result rests on understanding held by at least one person.
This is an answer to \ref{q:foundation}.
AI may accelerate any work built on a foundation that at least one person understands, and the research boundary of the zone lies where that condition fails.
\subsection{What AI did: a taxonomy}\label{sec:taxonomy}
To record what AI contributed to a piece of work, one must first say what it did there.
The more common question, whether AI is advanced automation or a genuine agent, is currently unproductive and distorted by commercial interests.
Mathematicians described the mass release of AI-generated proofs as a ``PR stunt''~\cite{royalsociety2026maths}, and the Leiden Declaration~\cite{leiden2026} advises policymakers, ``Don't believe the hype''.
Even capability benchmarks can be commissioned by the companies whose models they rank~\cite{glazer2024,epoch2025frontiermath}.
The useful question is not what an AI construct \emph{is}, but what, in a given piece of work, it \emph{did}.
\par
\begin{figure}[t]
  \centering
  \definecolor{concrete}{HTML}{1F5A96}
\definecolor{abstract}{HTML}{C0151B}  %
\definecolor{ink}{HTML}{4D4D4D}
\definecolor{soft}{HTML}{6E6E6E}

\begin{tikzpicture}[
  text=ink,
  act/.style={draw=#1, fill=white, line width=0.8pt, rounded corners=3pt,
              minimum width=8.0cm, minimum height=1.05cm, inner sep=0pt,
              anchor=north west},
  brace/.style={#1, line width=1.1pt, line cap=round, line join=round},
  note/.style={anchor=west, text width=6.9cm, align=flush left, inner sep=0pt,
              execute at begin node={\hyphenpenalty=10000\relax}},
]
  \def\step{1.2}  %
  \def\gap{0.5}   %

  \newcommand\activity[5]{%
    \pgfmathsetmacro\y{-#1*\step - (#1>3)*\gap}
    \node[act=#2] (b#1) at (0,\y) {};
    \node[font=\large\bfseries] at ($(b#1.west)+(0.6,0)$) {#3};
    \node[anchor=west, align=left, inner sep=0pt, font=\normalsize]
      at ($(b#1.west)+(1.2,0)$)
      {#4\\[-1pt]{\footnotesize\color{soft}#5}};
  }

  \activity{0}{concrete}{I}{Information discovery}{inter- and intra-domain discovery}
  \activity{1}{concrete}{II}{Computation\,/\,numerics}{computational abstraction}
  \activity{2}{concrete}{III}{Symbolic manipulation}{mathematical abstraction}
  \activity{3}{concrete}{IV}{Algorithmic automation}{automated abstraction}
  \activity{4}{abstract}{V}{Conjecture and proof}{proposing and proving new claims}
  \activity{5}{abstract}{VI}{Refutation}{testing and falsifying claims}

  \newcommand\group[5]{%
    \draw[brace=#3] ([xshift=0.25cm]b#1.north east) -- ++(0.2,0)
                    |- ([xshift=0.25cm]b#2.south east);
    \coordinate (m) at ($(b#1.north east)!0.5!(b#2.south east)$);
    \draw[brace=#3] ($(m)+(0.45,0)$) -- ++(0.2,0);
    \node[note] at ($(m)+(0.85,0)$)
      {{\normalsize\bfseries #4\par}\vspace{3pt}{\small #5\par}};
  }

  \group{0}{3}{concrete}
    {Existed before AI, now with a more abstract interface}
    {Supports the traditional method. Disclose the tool, but give no
     authorship, just as we would not credit ``the computer''.}
  \group{4}{5}{abstract}
    {Until recently done almost entirely by humans}
    {Prompts re-evaluation of science. Direct acknowledgement, with
     responsibility staying~human.}
\end{tikzpicture}  %
  \caption{Six research activities in which AI now takes part. Activities I--IV predate AI, which enhances them through more abstract interfaces. Their use should be disclosed, not credited. Activities V and VI were, until recently, carried out almost entirely by people. An AI's contribution to them merits direct acknowledgement, while responsibility remains with the human authors.}
  \label{fig:taxonomy}
\end{figure}
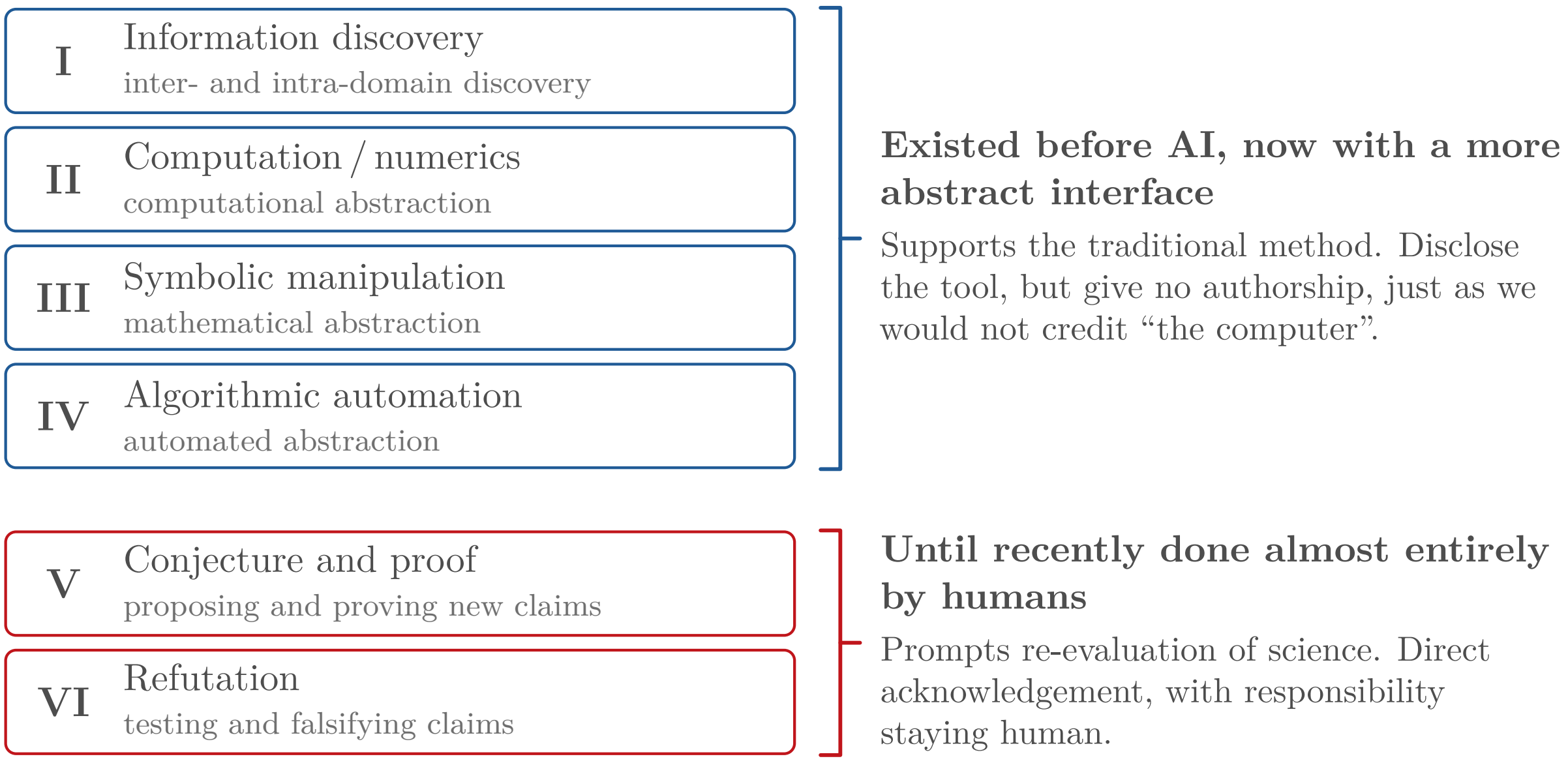

 I distinguish six activities (\figref{taxonomy}).
Four existed before AI, which enhances them by providing more efficient and more abstract interfaces.
They are (\tx{I})~\emph{information discovery} within and across domains, (\tx{II})~\emph{computation and numerics}, (\tx{III})~\emph{symbolic manipulation}, including high-level validation, and (\tx{IV})~\emph{algorithmic automation}.
Two were, until recently, carried out almost entirely by people: (\tx{V})~\emph{conjecture and proof}, and (\tx{VI})~\emph{refutation}.
Activities \tx{I--IV} continue the long arc of Section~\ref{sec:history}.
Asking an AI whether $A + B \Rightarrow C$ is, in kind, the same act as asking a computer algebra system to return \texttt{True} or \texttt{False}, an act physicists have delegated since REDUCE.
Activities \tx{V} and \tx{VI} are different.
They are where new abstractions are proposed, established and tested, and AI's participation in them requires us to re-examine how science records contributions.
\par The taxonomy can be applied to published accounts.
In Tao's account~\cite{tao2025erdos} of an Erd\H{o}s problem, AI took part in four activities.
\begin{enumerate}[label=(\textit{\roman*}),itemsep=1pt,topsep=3pt]
  \item AI literature search first missed relevant prior work, which a conventional search then found, and located a key recent paper on a later attempt (\tx{I}).
  \item An evolutionary search produced numerical bounds (\tx{II}).
  \item An AI system autonomously found a proof of a special case, and Lean checked it (\tx{III}, \tx{V}).
  \item A language model then assembled a draft proof, which Tao treated as unverified until it could be formalized or reproduced by hand (\tx{V}).
\end{enumerate}
One project thus spanned both the established activities and the new ones, so a bare statement that AI was used would not say what it did.
\par I turn next to a case that involves both proof and refutation (\tx{V}, \tx{VI}).
Aaronson~\cite{aaronson2025qma} reports that a language model supplied a key step in a quantum complexity result.
The model's first answer was wrong, and a reader later proposed a simplification of the step.
This was an AI contribution to proof (\tx{V}), followed by human refutation and improvement (\tx{VI}).
\par Consider also the Alpöge--Claude proof of the Riemann hypothesis (Section~\ref{sec:history}).
It is the largest case so far, and the taxonomy separates it into three activities.
The formalization and its independent kernel checks are symbolic manipulation and validation (\tx{III}), at a scale of 17 million lines and 175{,}187 modules~\cite{constantin2026tnw}.
An early analysis~\cite{askianakis2026recombining} of 58 selected steps in the proof finds that every one uses a technique documented before the proof appeared.
In 48 of them, an earlier argument performs the complete inference for a comparable purpose.
Much of the contribution examined so far is therefore discovery and recombination across the literature (\tx{I}).
The novelty lies in finding hypotheses under which those arguments hold jointly.
This is the work of conjecture and proof (\tx{V}), and it is exactly where, on the same analysis, mathematical judgement still matters.
\par Two recent cases outside mathematics show the same separation.
Asked by a graduate student to search public TESS data for Planet Nine, Claude Fable 5.2 wrote its own shift-and-stack software and tested tens of thousands of candidate trajectories (\tx{II}, \tx{IV})~\cite{collins2026techradar}.
It did not find Planet Nine.
Within five hours it had instead flagged a faint moving object, now the dwarf-planet candidate TESS TNO-2, which an MIT team had found independently~\cite{howell2026space,collins2026techradar}.
The candidate was a conjecture (\tx{V}) in the plain sense, and the student tested it against archival Subaru images before it was made public (\tx{VI})~\cite{howell2026space}.
The abstract target failed, while the concrete labour of the search produced something unexpected.
\par Anthropic's Claude Conjectures shows the same pattern at scale.
Over two months, thousands of Claude agents working through public genome and protein-structure data produced tens of thousands of candidate discoveries (\tx{I}, \tx{V}).
Of these, 270, each reviewed by human scientists, were published as an open catalogue~\cite{riley2026siliconangle,nolan2026fortune}.
None had been confirmed by experiment at launch, although Anthropic reported early laboratory evidence for four.
It is offering up to \$100 million in grants for others to test them~\cite{nolan2026fortune}.
Here conjecture is abundant, and the experiments that would confirm or refute it fall to people.
Abundance is not yet a track record, however.
On current evidence, AI has a clear record in refutation, particularly in finding counterexamples, and a rapidly growing one in proof~\cite{ams_whitepaper2026}.
For conjecture, there is not yet even an agreed way to test whether AI can produce interesting conjectures~\cite{ams_whitepaper2026}.
I therefore treat \tx{VI} as demonstrated and \tx{V} as emerging, with proof well ahead of conjecture.
\par The taxonomy differs from classifications by autonomy or role~\cite{krenn2022,piochi2026} in two respects.
Its categories are the activities of the scientific method, so they can be applied to a single paper without a judgement about the system's general abilities.
And they divide where credit must divide.
The line between activities \tx{I--IV} and \tx{V--VI} is the line that acknowledgement should follow.
Piochi~\cite{piochi2026} also maps AI contributions to credit, from a mention in the methods to an acknowledgement, but grades them by how autonomously the system worked.
The taxonomy here grades credit instead by what AI did, so that any AI contribution to conjecture, proof or refutation is acknowledged directly, however closely it was directed.
The Generative AI Delegation Taxonomy (GAIDeT)~\cite{suchikova2026gaidet} shares the first of the two respects by recording which tasks, at which stage of a project, were delegated to AI.
It answers its authors' earlier call~\cite{suchikova2025contribution} for a taxonomy of AI contributions, made so that AI's role would be acknowledged without being exaggerated or understated.
It is finer than the taxonomy here, and well suited to a disclosure statement, but its authors present it as a taxonomy of delegation, not of contribution, so it does not separate the tasks that merit acknowledgement from those that do not.
The NIST AI Use Taxonomy~\cite{theofanos2024} goes further in the same direction.
Its sixteen activities are independent of technique and domain, and describe how an AI system contributes to a given task.
Its purpose is measurement and evaluation, however, and its activities are generic, so they include neither proof nor refutation and draw no line for credit.
The taxonomy here is coarser by design, because its purpose is to locate the one line that credit must follow.
That line divides credit, not authorship.
On both sides of it, responsibility for the work stays with the human authors, so an AI credited with a proof does not thereby become one of them (Section~\ref{sec:acknowledgement}).
\subsection{Acknowledgement: separating credit from responsibility}\label{sec:acknowledgement}
The rule my group currently follows, which we call the \textit{Acknowledgement Rule}, draws a boundary between credit and responsibility that reflects the taxonomy~(\figref{taxonomy}).
We disclose which of the six activities AI took part in.
For activities \tx{I--IV}, that disclosure is sufficient, because there AI enhances functions that computers already performed before it.
For activities \tx{V} and \tx{VI}, we give the AI \emph{direct acknowledgement} by stating specifically which conjectures it proposed, which proofs or proof steps it supplied, and which claims it refuted.
In both cases, responsibility for correctness and for the completeness of citation remains entirely with the human authors.
In principle, the rule applies to institutions as well as authors, so a funder or journal that uses AI in assessment should disclose it in the same way.
\par The Acknowledgement Rule agrees with current policy on authorship and goes further on credit.
Every major body whose published position I have reviewed refuses AI authorship, or holds that AI cannot be accountable for published work, including the APS~\cite{aps2026policy}, IOP Publishing~\cite{iop2026policy}, arXiv~\cite{arxiv2023policy}, Nature~\cite{nature2023editorial}, Science~\cite{thorp2023}, the ICMJE~\cite{icmje}, COPE~\cite{cope2023} and the Leiden Declaration~\cite{leiden2026}.
On accountability I agree.
But authorship joins credit and accountability~\cite{mcnutt2018}, and refusing it settles only the second.
Physics already separates the two.
In large collaborations, such as the International Gravitational-Wave Observatory Network (IGWN)~\cite{abbott2016gw150914}, the ATLAS and CMS experiments at CERN~\cite{atlas2012higgs,cms2012higgs} and the science working groups of the Square Kilometre Array (SKA)~\cite{ska2020redbook}, no individual author can vouch for every part of a paper.
The joint ATLAS and CMS measurement of the Higgs boson mass~\cite{atlascms2015higgsmass} lists more than 5000 authors.
Credit goes to every name on the author list, but accountability does not.
\par Resnik and Hosseini~\cite{resnik2026disclosure} draw the same separation for AI, arguing that credit for a substantial contribution does not make an AI tool an author, because it cannot accept responsibility for the work.
They also grade disclosure by how intentional and substantial the use is, and place proposing hypotheses and analysing data in the same mandatory grade.
Among the uses that are disclosed, the Acknowledgement Rule decides which are credited, so a proposed hypothesis (\tx{V}) is acknowledged directly and an analysis of data (\tx{II}) is not.
Schwartz's paper~\cite{schwartz2026csudakov} shows the form this takes, stating the AI's part in its abstract and its statement of author contributions.
\par The cases of Section~\ref{sec:taxonomy} test the rule's parts in turn.
In the Planet Nine search, the MIT team invited the student onto its paper as a co-author~\cite{collins2026techradar}, while Claude's conjecture is recorded in the student's own account~\cite{koblischke2026dwarf} of the search.
Authorship and credit travelled separately.
Anthropic waives intellectual property in its catalogue of Claude Conjectures, saying that credit ``belongs to whoever pursues this and turns one of these into something''~\cite{nolan2026fortune}.
That waives a claim on the result, the kind authorship confers, not the record of who contributed what, so a paper that confirms a catalogued conjecture should still acknowledge its AI source directly.
\par The Riemann case tests responsibility.
The literature~\cite{banks2026alpoge,askianakis2026recombining} already names the ``Alpöge--Claude proof'', a direct acknowledgement in practice.
Because every step examined so far uses a technique documented before the proof appeared, citing the human work the model recombined is a substantial task, and it falls to the human authors.
Correctness is harder.
The objection that no human can ``be responsible for, or even \ldots understand'' the proof~\cite{constantin2026tnw} is the accountability concern of the policies above in its sharpest form.
The response follows the model of a large collaboration.
A readable rewrite has reduced the formalization to under 3\% of its original length~\cite{takamatsu2026pruned}, and an open project~\cite{hassanat2026atlas} divides its review into units that individual mathematicians check and approve.
Until that work is complete, the result rests on a foundation that is formally sound but not yet human.
This is the condition that the workflow of Section~\ref{sec:workflow} is designed to avoid.
\begin{figure}[b!]
\vspace{-4pt}
\begin{keybox}{box:teaching}{Teaching the full cycle}
  \keyline{Premise}{The training edge of the zone lies where AI would skip hands-on work that a student still needs.}
  \keyline{Proposal}{An experimental course teaches core skills by hand and offers optional harder problems that students may solve by any means, AI included. Alongside the final exam, students are assessed in person, by a short talk with live questions or by a quiz.}
  \keyline{Punchline}{What the talk or quiz grades is the \textbf{full cycle}, the student's movement from concrete to abstract and back, shown live (Q3).}
\end{keybox}
\vspace{-14pt}
\end{figure}
\par The Acknowledgement Rule also answers a concern that AI can obscure collective human labour~\cite{leiden2026}.
The cases of Leavitt and Rubin show that contributions not recorded precisely are absorbed by whoever holds the pen, and disclosure without specificity repeats that pattern at scale.
The same holds for institutions, since AI already helps to write peer review and to screen grant proposals (Section~\ref{sec:strain}).
Precise acknowledgement keeps both kinds of contribution visible: the specific work the model did, and, by implication, the human labour on which the model was trained.
This is the answer to \ref{q:credit}.
Credit follows what AI did, stated precisely, while authorship, and the responsibility it carries, stays with people.
\section{Teaching: deliberate cycles between the concrete and the abstract}\label{sec:teaching}
The training boundary lies where AI removes a concrete journey that the student still needs (Box~\ref{box:teaching}).
The design I describe keeps that journey, and uses AI to make the full cycle, from the concrete to the abstract and back, cheap enough to repeat.
It is an experiment now under way in my third-year course on general relativity at King's College London~\cite{london_grforeveryone}, not a settled or evaluated design.
\par I begin with the evidence on AI and learning, which cuts both ways, and then describe the cycle the design is built around and the course that puts it into practice.
I end with the equity risk the design carries.
\paragraph{The evidence cuts both ways.}
Unrestricted access to AI can harm learning.
In a field experiment~\cite{Bastani2025} with about a thousand high-school students, unrestricted access to GPT-4 improved performance on practice problems, but once access was removed those students did about $17$\% worse than controls.
In the same experiment, the same model, built into a tutor with pedagogical safeguards, largely removed the harm.
The difference lay in the construct, not the underlying AI model.
Students who use language models to substitute for learning activities cover more ground but understand less, whereas those who use them to complement learning understand more.
The gap between students with low and high prior knowledge also widens~\cite{Lehmann2025}.
Yet carefully scaffolded use can help.
In a randomized trial~\cite{Kestin2025} in introductory physics, a structured AI tutor produced roughly twice the median learning gains of in-class active learning, in less time.
The trial covered only students' first exposure to new material, and its authors do not claim that the result extends to higher-order skills, such as combining ideas to solve complex problems.
A small study~\cite{Kosmyna2025}, not yet peer reviewed, suggests that order matters.
Participants who wrote without AI before using it showed better recall and stronger neural engagement than those who used AI first.
The reconciling principle is that of desirable difficulties~\cite{Bjork2011}.
Some effort slows apparent progress but builds durable learning, and AI should remove only the other kind.
\paragraph{The cycle.}
The design of my course on general relativity runs a cycle with two legs.
The first, from concrete skills to abstraction, is \emph{concreteness fading}, a well-studied approach in mathematics and science instruction~\cite{Fyfe2014,FyfeNathan2019}.
The second, from an abstraction back to new concrete skills, is the leg that the fading literature treats as an outcome, transfer, rather than as a stage of instruction.
It has a tradition of its own.
Davydov~\cite{davydov1990}, building on Vygotsky, argued that learning should move from the abstract to the concrete.
Students start from one core idea and build it into a detailed, connected understanding.
Roth and Hwang~\cite{roth2006} go further, arguing that learning is a single movement in both directions at once, not two stages.
The design separates the two legs only so that each can be taught and assessed, and then it repeats them.
As Section~\ref{sec:history} argued for the two movements in general, either leg can begin a cycle.
What AI changes is the cost of the abstract leg, so that a course can now afford to run the full cycle many times in a term rather than once.
\begin{figure}[t]
  \centering
  \definecolor{concrete}{HTML}{1F5A96}
\definecolor{abstract}{HTML}{C0151B}  %
\definecolor{ink}{HTML}{4D4D4D}
\definecolor{soft}{HTML}{6E6E6E}
\definecolor{gold}{HTML}{D4A017}
\begin{tikzpicture}[
  text=ink, font=\footnotesize,
  box/.style={draw=#1, fill=white, line width=0.8pt, rounded corners=3pt,
              align=center, inner xsep=4pt, inner ysep=4pt, text width=2.6cm},
  optional/.style={box=#1, dashed},
  tri/.style={box=#1, text width=3.0cm},
  outcome/.style={box=#1, double, double distance=1.2pt},
  flow/.style={-{Stealth[length=5pt]}, line width=0.8pt, draw=#1},
  note/.style={align=center, font=\scriptsize, text=soft, inner sep=2pt},
  every node/.append style={execute at begin node={\hyphenpenalty=10000\relax}},
]
  \def\cycR{2.5cm}
  \coordinate (O) at (0,0);
  \node[box=concrete]     (K) at (240:\cycR) {\textbf{Concrete core}\\core skills by hand, even where they could be automated};
  \node[optional=abstract] (B) at (120:\cycR) {\textbf{Beyond the Course}\\optional; any means, including AI, with prompts as guardrails};
  \node[box=concrete]     (R) at (0:\cycR) {\textbf{Return to the concrete}\\check the abstraction against one's own result};
  \node[star, star points=5, star point ratio=2.4, minimum size=9pt, inner sep=0pt,
        fill=gold, draw=gold!70!black, line width=0.4pt] (start) at ($(K.west)+(-0.62,0.22)$) {};
  \node[note, anchor=north, inner sep=1pt, yshift=-2pt] at (start.south) {starting\\point};
  \draw[flow=ink] (K) to[bend left=42] node[note, auto] {fading} (B);
  \draw[flow=ink] (B) to[bend left=42] node[note, auto] {re-grounding} (R);
  \draw[flow=ink] (R) to[bend left=42] node[note, auto, pos=0.5] {next topic:\\a new cycle} (K);

  \def\triS{3.8}
  \coordinate (J) at ($(R.east)+(0.5,0)$);
  \path (J); \pgfgetlastxy{\jx}{\jy}
  \pgfmathsetmacro{\yR}{\jy/28.4527559}        %
  \pgfmathsetmacro{\xL}{\jx/28.4527559 + 2.15} %
  \node[tri=ink] (C) at (\xL, \yR+\triS/2) {\textbf{Course conference}\\short talk with live questions, ending on the ``story of the answer''};
  \node[tri=ink] (Q) at (\xL, \yR-\triS/2) {\textbf{Quiz}\\conventional, in person};
  \node[outcome=ink, text width=2.8cm] (M) at ({\xL + 0.8660254*\triS}, \yR) {\textbf{Better mark counts}\\both routes are synchronous};
  \draw[flow=ink] (C) -- ($(M.west)+(0,0.28)$);
  \draw[flow=ink] (Q) -- ($(M.west)+(0,-0.28)$);

  \draw[line width=0.8pt, draw=concrete] (R.east) -- (J);
  \draw[flow=concrete] (J) |- (C.west);
  \draw[flow=concrete] (J) |- (Q.west);
  \fill[concrete] (J) circle (1.4pt);
  \node[note, anchor=west, xshift=2pt] at (J) {student\\chooses};
\end{tikzpicture}  %
  \caption{The teaching design (an experiment in progress). Each topic runs one cycle. Core skills are learned by hand. Optional ``Beyond the Course'' problems reach an abstraction from current research by any means, including AI. The student then returns to the concrete by checking that abstraction against their own result. Assessment is synchronous. Alongside the final exam, students choose a course-conference talk with live questions or a quiz. Students may do both, and the better mark counts.}
  \label{fig:course}
\end{figure}
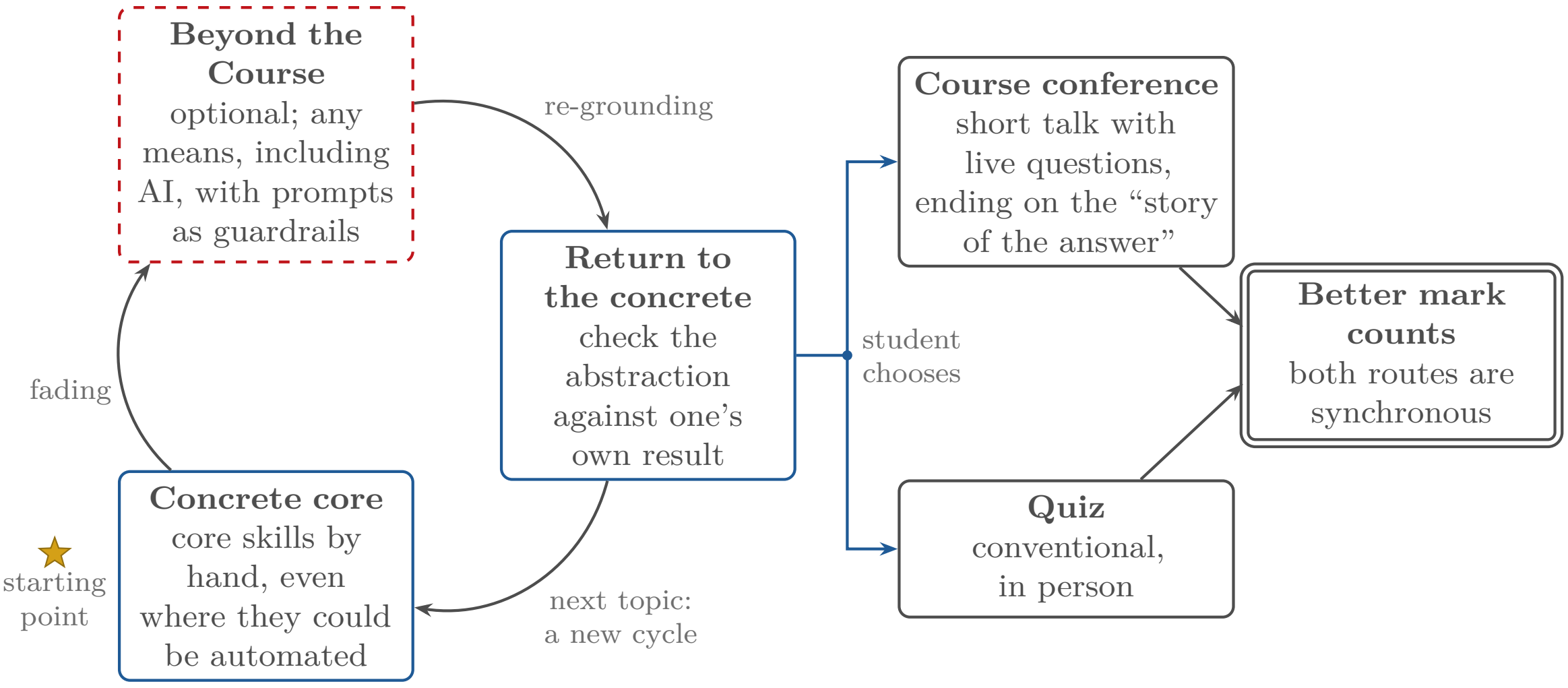
\paragraph{The design.}
The course has three elements (\figref{course}).
First, core skills are learned by hand, even where they could be automated: index manipulation, Christoffel symbols, curvature and geodesics.
This is the foundation on which the benefits of AI in teaching depend, since students must understand enough to evaluate what a model gives them~\cite{ams_whitepaper2026}.
It is also where difficulty is deliberately preserved.
\par Second, optional ``Beyond the Course'' problems connect each topic to an abstraction in current research.
Students may attempt them by any means they are comfortable with, including but not limited to AI.
The prompting guidance acts as a guardrail, asking the model for summaries, practice problems and open questions, not for answers.
In one example being developed, students who have computed the Riemann tensor of the Schwarzschild metric from Christoffel symbols are invited to have a model derive it again with Cartan's structure equations.
The course text~\cite{london_grforeveryone} describes this as a quicker route, and students then check the model's result against their own.
The abstraction is reached quickly.
The check is the return to the concrete.
Because the problems are optional, students who prefer not to use AI lose nothing, consistent with the recommendation~\cite{ams_whitepaper2026} that AI use be required only where it is itself the stated learning outcome.
\par Third, assessment is synchronous.
Students choose between a short talk at a course conference, with live questions from peers and the instructor, and a conventional quiz.
Students may do both, and the better mark counts.
This choice sits alongside the final exam, which the design leaves unchanged.
The talk follows a light slide template that ends on the ``story of the answer'', which tells how the student moved from a concrete calculation to an abstract result and back.
The rationale comes from Maynard, as quoted in a recent white paper~\cite{ams_whitepaper2026}.
Once frontier models are ubiquitous, any evidence that is assessed asynchronously, in a medium that such a model can generate, ceases to carry information about the student's internal states.
Seven in ten academics who responded to the Martingale Foundation's survey~\cite{martingale2026} expect PhD assessment to give more weight to oral examination.
Student conferences~\cite{Larkin2014} and oral assessment~\cite{Joughin1998,Huxham2012} are established.
What is new is their combination with student choice and with an explicit place for AI.
\paragraph{Equity.}
The design carries an equity risk.
Optional work is taken up most by students who are already ahead, and AI tends to widen gaps in prior knowledge~\cite{Lehmann2025}.
Many students have also been unable to use AI tools because of their cost~\cite{martingale2026}.
Two mitigations are part of the design: one Beyond the Course problem each term is worked through in class, and the prompts are written for freely available tools.
The choice between talk and quiz also accommodates students for whom oral assessment is a source of anxiety~\cite{Huxham2012}.
\par This is the answer to \ref{q:training}, for now.
What the talk or quiz assesses is the student's movement between the concrete and the abstract, shown live, and that movement is something an AI cannot perform on the student's behalf.
Whether the design achieves this is an empirical question, and I aim to report its results, positive or negative, as the experiment proceeds.
\begin{figure}[t!]
\vspace{-4pt}
\begin{keybox}{box:discussion}{What the method needs, and where it stops}
  \keyline{Premise}{Q1--Q3 have short-term answers, but the method needs support to last, will change, and has limits.}
  \keyline{Proposal}{Five supporting structures, in funding, academia, presentation, policy and culture, with worked examples and two thought experiments on the Universal Goldilocks Problem, and a forecast of how the method may change over the next five to fifteen years.}
  \keyline{Punchline}{The method is a reference point that will date, and its purpose is to be refuted and replaced.}
\end{keybox}
\vspace{-14pt}
\end{figure}
\section{Discussion and open questions}\label{sec:discussion}
Sections~\ref{sec:method} and~\ref{sec:teaching} answer Q1--Q3 for the short term (Box~\ref{box:discussion}).
This section asks three further questions: what structures the method needs in order to last, how it may change over the next decade, and where it stops.
\subsection{From method to structure: five proposals}\label{sec:proposals}
I anticipate that the polycritical method cannot sustain itself.
Collaboration with AI (\wf{D$_2$}) depends on institutional support (\wf{a4}), and the acceleration it produces (\wf{E}) is in tension with human capacity (\wf{a5}).
The taxonomy shows that support is safest in the short term in activities \tx{I--IV}, in which AI gives more abstract interfaces to work that people already understand.
AI's part in conjecture, proof and refutation (\tx{V--VI}) is still being worked out.
I propose five structures, each agile enough to move with the Goldilocks zone and simple enough to scale.
Some apply the method to institutions as well as to researchers, including how funders and reviewers use AI themselves.
Each comes with a concrete example or a thought experiment, and the last two carry the method beyond physics.
\begin{enumerate}[label=(\arabic*),ref=\arabic*,itemsep=2pt,topsep=3pt]
\item \label{prop:funding}\textbf{Funding.} Funders shape the Goldilocks zone in three roles, through what they fund, what they ask of applicants and how they use AI themselves.
\par\emph{What they fund.} In the short term, science funding for AI should concentrate on activities \tx{I--IV}, where it strengthens the passage from a human foundation (\wf{C}) to collaboration (\wf{D$_2$}).
Claude Conjectures is one working model.
An AI lab publishes AI-generated conjectures and pays human researchers, \$120{,}000 in cash and \$100{,}000 in model credits per project, to concretize them in their own laboratories, while claiming no credit or intellectual property~\cite{riley2026siliconangle,nolan2026fortune}.
\par\emph{What they ask.} Funders could ask applicants to show that they can move from a human foundation (\wf{C}) to collaboration with AI (\wf{D$_2$}), and make good use of the acceleration that follows (\wf{E}).
\par\emph{How they use AI.} Funders should hold themselves to the standard they set for applicants, and disclose their own use of AI in a way consistent with, but not limited to, the taxonomy of Section~\ref{sec:taxonomy}.
UKRI~\cite{ukri2024genai}, for example, expects applicants to be transparent about substantive use of generative AI and bars its assessors from using it except to refine language, but its policy sets out no matching duty for the funder to disclose its own use.
\begin{examplebar}
\phantomsection\label{ex:crane}%
\textbf{{Concrete example:} \textit{\textcolor{boxred}{Disclose AI screening of proposals.}}} In 2026, CRANE, a UKRI-funded network for cybersecurity research, used several AI models to triage 179 proposals, and almost half were rejected without being read by a person~\cite{jones2026cranealarm,jones2026cranereassess}.
Its call had said only that it ``may use AI tools in initial assessment''~\cite{jones2026cranealarm}.
After protests, the network apologized for not being ``transparent enough'' and agreed to re-review every application that the AI had screened out~\cite{jones2026cranereassess}.
A funder that uses AI to screen proposals should disclose that it does so, which model it used and with which prompt, and whether a person oversaw the screening and, if so, how.
A rejected applicant should then have a fixed period in which to reply in writing, and the reply should be read by a person with the authority to reverse the decision.
This is the remedy that Section~\ref{sec:strain} found missing for false rejections in peer review.
The question is pressing, because UKRI itself~\cite{ukri2026modernises} now plans to explore ``the safe use of AI-assisted assessment'', starting with a retrospective trial.
\end{examplebar}
\item \label{prop:academia}\textbf{Academia.} Workshops, conferences and journals should be built around early-career researchers and activities \tx{I--IV}.
Prestige would then attach to the people who build the tools, methods, data and formalizations through which AI enters research.
This extends the present practice of crediting instrument builders and code authors, and is consistent with the Acknowledgement Rule of Section~\ref{sec:acknowledgement}, under which AI's part in these activities is disclosed rather than acknowledged directly, so the credit goes to the people who built the tools.
\begin{examplebar}
\phantomsection\label{ex:peerreview}%
\textbf{{Concrete example:} \textit{\textcolor{boxred}{Peer review workshops.}}} Research communities should hold peer-review workshops, each producing a white paper on best practice for AI use at every stage of the process, from the training of early-career researchers to writing and submission, editorial practice, refereeing itself and the AI audits that now follow publication~\cite{buffett2026auditscience}.
Section~\ref{sec:strain} showed why such guidance is needed.
Language models already write part of peer review, hidden instructions can manipulate them, and a false rejection caused by undisclosed AI use has no remedy.
Flags from AI audits of published work can be misused before anyone has adjudicated them~\cite{florko2026greataudit,mast2026witchhunt}.
Some practice worth codifying already exists, such as having a model from a second family try to refute each finding before it is published~\cite{buffett2026auditscience}.
For editorial workflows, Hyde, Chodacki and Shannon~\cite{hyde2023} propose points at which people review and approve each AI contribution, and an opt-in approach in which authors and publishers are told how far AI is involved.
The workshops are an instance of the polycritical method applied beyond research itself.
People first form a consensus on the practices and outcomes they want, and only then interface with AI constructs, the order of Section~\ref{sec:workflow}.
The workshops should recur even after a consensus appears to have formed around a targeted Goldilocks state, because the zone moves as AI changes.
\end{examplebar}
\item \label{prop:presentation}\textbf{Presentation.} Papers and talks should document the cycles between the concrete and the abstract by which a result was reached, and disclose which of activities \tx{I--IV} and \tx{V--VI} an AI performed.
People who disclose AI use are currently trusted less than those who do not~\cite{schilke2025transparency}, and researchers who delegate research tasks to AI are judged less trustworthy~\cite{niszczota2023judgements}.
Such documentation therefore needs a cultural norm in which disclosure is expected rather than stigmatized, with the traditional route (\wf{D$_1$}) fully legitimate alongside it.
\begin{examplebar}
\phantomsection\label{ex:madeby}%
\textbf{Concrete example: \textcolor{boxred}{\textit{How this essay was made}.}} This essay was written through two cycles of the workflow in \figref{workflow}, and its making can be documented in the way proposed here.
The human foundation (\wf{C}) came first, in handwritten notes, voice recordings, drawings and an initial collection of research sources.
The only AI use at this stage was the transcription of the recordings (\tx{IV}).
Collaboration with AI (\wf{D$_2$}) then accelerated the writing.
I worked with Claude Code at several levels of abstraction, from drafting sentences to restructuring sections and revising the argument as a whole (\tx{IV}).
I directed each step myself rather than delegating the essay to an autonomous agent.
A second cycle then returned to the concrete.
I revised the sources myself and refined the text by hand, sentence by sentence.
AI checks ran at several levels of abstraction, from individual citations and claims to the consistency of the argument across sections (\tx{I}, \tx{III}).
Human checks ran at similar levels, through feedback from colleagues on both details and the whole argument, and wider community feedback will follow the preprint.
Every AI activity here lies in \tx{I--IV}, so under the Acknowledgement Rule of Section~\ref{sec:acknowledgement} its use is disclosed rather than acknowledged directly, and responsibility for the essay, including the completeness of its citations, is mine.
\end{examplebar}
\item \label{prop:policy}\textbf{Policy.} States and their institutions should partner with AI labs to give strong incentives to initiatives in the Goldilocks zone. Public compute is one such initiative, and it would also lower the cost barrier noted in Section~\ref{sec:teaching}. Fellowships that pair access to AI with human training are another, and they would carry the teaching design of that section beyond the classroom.
Public oversight should accompany these partnerships, both to keep claims honest~\cite{leiden2026} and to stop unequal access from amplifying the Matthew effect~\cite{merton1968,hao2025}.
\begin{examplebar}
\phantomsection\label{ex:thinktank}%
\textbf{{Thought experiment:} \textit{\textcolor{boxred}{A think tank for the Universal Goldilocks Problem.}}} This essay addresses the Goldilocks problem of AI use in theoretical physics.
A useful test of the polycritical method is whether it scales beyond that field.
The furthest such extension is the \emph{Universal Goldilocks Problem}, the problem of how to balance human interests with technologies such as AI, biotechnology and quantum technology.
AI labs claim that their systems will help humanity solve its most urgent problems~\cite{amodei2024}.
A think tank devoted to the Universal Goldilocks Problem would be a vehicle for that claim that people, rather than the labs, steer.
It would apply a version of the polycritical method tailored to each domain, and compare the zones it finds across domains.
In medicine or climate, for example, a human consensus on the outcomes wanted would come first, and AI would then accelerate only the work that is understood.
Partnerships between states and AI labs could fund such a think tank, provided that no single lab or state controls its agenda.
Its funding should follow a model of checks and balances, with guardrails that are strongly enforceable, so that no funder can steer its conclusions or withdraw support in response to them.
Public oversight of the kind proposed above would then hold to account both the think tank and the claims of the labs that fund it.
\end{examplebar}
\item \label{prop:culture}\textbf{Culture.} The hardest proposal may be that local and international groups should begin discussions about a \emph{realignment of the possible}.
If AI continues to accelerate, the limits on research will be set less by time, resources or individual capacity, and more by ambition.
That may require unlearning a sense of caution that says there is not enough time, or that we are not clever enough, to carry out our most ambitious ideas.
These discussions must include those who are sceptical of AI, since they too will decide where the zone lies.
\begin{examplebar}
\phantomsection\label{ex:debate}%
\textbf{{Thought experiment:} \textit{\textcolor{boxred}{Debate societies, revived.}}} Work on the Universal Goldilocks Problem needs engagement from the whole of society, from individuals up to states and collectives of states.
History suggests that collective action at such scales needs a cultural shift to generate, coordinate and sustain it.
A think tank cannot supply that shift, because its proposals rest on the cultural attitudes of the people who make them.
In the view of \figref{culture}, culture leads and institutions follow, so the shift has to begin there.
One movement that could supply it is a revival of the debate society.
Debating societies, coffee houses and salons helped to form the public sphere from which modern liberal democracies grew~\cite{habermas1989}.
In London in 1780, thirty-three debating societies met in rooms seating up to 1,200, open to anyone who could pay a small price of admission, and women spoke at most of them~\cite{andrew1996}.
They debated questions that ranged from marriage to the war with the American colonies, and were seen as dangerous enough for the government to repress them in the 1790s, after which those that survived could debate only non-political questions~\cite{andrew1996,thale1989}.
In Massachusetts between 1772 and 1774, the Boston Committee of Correspondence prompted committees in town after town, which shaped their response through instructions voted in town meetings and through conventions that drew delegates from as many as 100 of the province's 250 towns~\cite{brown1970}.
In the decades before the American Civil War, lyceums brought debate and public lectures to towns from New England to the Midwest, and helped to shape a sense of nationhood through communal participation~\cite{ray2005}.
A modern debate society might combine in-person events, social media and decentralized organization, so that the outcomes of local debates scale up to community, national and international discourse and consensus.
Tools for this already exist.
Polis~\cite{small2021polis} maps the opinions of large groups and finds the statements that win agreement across divides.
An AI lab~\cite{huang2024ccai} has used it to draft a constitution for a language model from public input.
Ireland's 2016--18 Citizens' Assembly showed that a randomly selected group of citizens can deliberate on a divisive question ahead of a national referendum~\cite{farrell2019systematizing}.
A revived debate society would include those who are sceptical of AI from the start.
Its outcomes could feed the think tank of the previous proposal, whose analyses would return to the societies for debate.
The two bodies would then form a cycle between the concrete and the abstract, the same cycle on which the polycritical method rests.
\end{examplebar}
\end{enumerate}

\begin{wrapfigure}{r}{0.44\textwidth}
  \vspace{-1.2\baselineskip}
  \centering
  \includegraphics[width=0.44\textwidth]{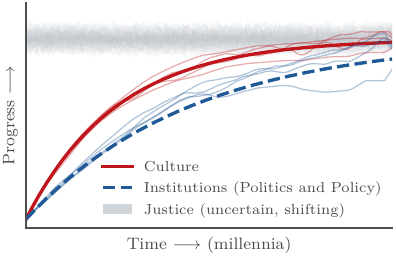}
  \caption{My schematic view (not data). Culture leads, institutions follow, and neither path is deterministic. Justice is a blurred, uncertain region.}
  \label{fig:culture}
  \vspace{-1\baselineskip}
\end{wrapfigure}
\medskip
\medskip
\par I list culture last, and call it hardest, because I expect it to lead.
For the same reason, culture is the most important.
Figure~\ref{fig:culture} sketches my schematic view of why.
In that view, culture tends to move towards justice ahead of institutions, and politics and policy follow, both along paths that are far from deterministic.
The figure is an extreme simplification of a high-dimensional story.
Justice, for example, is not a fixed concept.
In any age it is uncertain, and over time its definition is arguably inseparable from the current state of institutions and of the cultures they reflect.
That is why the figure draws it as a blurred and shifting region rather than as a line.
With these caveats, the view suggests that the Goldilocks zone will be found first in how communities talk about AI, and only later in their rules.
\subsection{The method in the near term}\label{sec:nearterm}
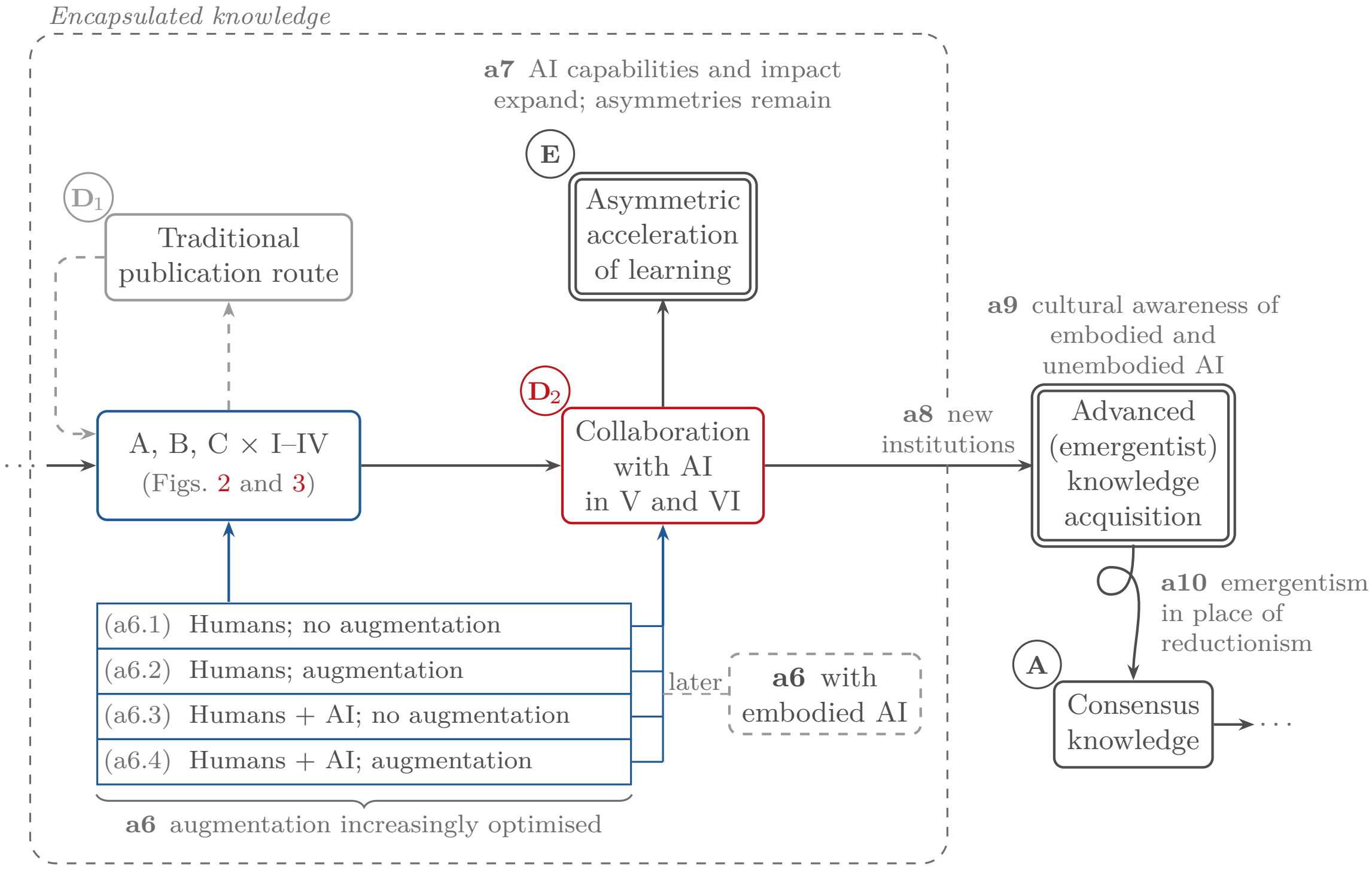
\begin{figure}[t]
  \centering
  \definecolor{concrete}{HTML}{1F5A96}
\definecolor{abstract}{HTML}{C0151B}  %
\definecolor{ink}{HTML}{4D4D4D}
\definecolor{soft}{HTML}{6E6E6E}
\definecolor{muted}{HTML}{9A9A9A}

\begin{tikzpicture}[
  text=ink, font=\footnotesize,
  box/.style={draw=#1, fill=white, line width=0.8pt, rounded corners=3pt,
              align=center, inner xsep=4pt, inner ysep=4pt},
  outcome/.style={box=#1, double, double distance=1.2pt},
  tag/.style={circle, draw=#1, fill=white, text=#1, line width=0.6pt,
              inner sep=0.5pt, minimum size=15pt, font=\scriptsize\bfseries,
              text height=1.5ex, text depth=0.3ex},
  flow/.style={-{Stealth[length=5pt]}, line width=0.8pt, draw=#1},
  row/.style={draw=concrete, fill=white, line width=0.6pt, minimum width=5.9cm,
              text width=5.7cm, align=left, minimum height=0.5cm,
              inner xsep=0.1cm, inner ysep=0pt, anchor=north west,
              font=\scriptsize},
  note/.style={align=center, font=\scriptsize, text=soft, inner sep=0pt},
  every node/.append style={execute at begin node={\hyphenpenalty=10000\relax}},
]
  \newcommand\ann[1]{\textbf{#1}\enspace}

  \node[box=concrete, minimum height=1.2cm, minimum width=2.9cm] (P) at (1.45,0)
    {A, B, C $\times$ I--IV\\[1pt]{\scriptsize\color{soft}(Figs.~\ref{fig:workflow} and \ref{fig:taxonomy})}};
  \node[box=abstract, minimum height=1.2cm] (D) at (6.25,0)
    {Collaboration\\with AI\\in V and VI};
  \node[outcome=ink, minimum height=1.2cm] (G) at (11.45,0)
    {Advanced\\(emergentist)\\knowledge\\acquisition};
  \node[box=ink, below=1.5cm of G] (A2) {Consensus\\knowledge};

  \node[box=muted, above=1.2cm of P] (F) {Traditional\\publication route};
  \node[outcome=ink, above=1.2cm of D] (E) {Asymmetric\\acceleration\\of learning};

  \coordinate (S0) at ($(P.south west)+(0,-0.9)$);
  \foreach \i/\n/\t in {0/1/Humans; no augmentation,
                        1/2/Humans; augmentation,
                        2/3/Humans + AI; no augmentation,
                        3/4/Humans + AI; augmentation}
    \node[row] (r\i) at ($(S0)+(0,-0.5*\i)$)
      {\makebox[0.95cm][l]{\textcolor{soft}{(a6.\n)}}\t};
  \node[fit=(r0)(r3), inner sep=0pt] (S) {};
  \coordinate (bus) at (D.south |- S.east);

  \draw[flow=ink]  ($(P.west)+(-0.55,0)$) node[left, text=soft, inner sep=1pt] {\dots} -- (P);
  \draw[flow=ink]  (P) -- (D);
  \draw[flow=ink]  (D) -- (G);
  \draw[flow=muted, dashed] (P) -- (F);
  \coordinate (Pin) at ($(P.west)+(0,0.35)$);
  \coordinate (Pout) at ($(Pin)+(-0.45,0)$);
  \draw[flow=muted, dashed, rounded corners=5pt] (F.west) -- (F.west -| Pout) -- (Pout) -- (Pin);
  \draw[flow=ink]  (D) -- (E);
  \foreach \i in {0,...,3}
    \draw[line width=0.6pt, draw=concrete] (r\i.east) -- (r\i.east -| bus);
  \draw[line width=0.6pt, draw=concrete] (r3.east -| bus) -- (r0.east -| bus);
  \draw[flow=concrete] (r0.east -| bus) -- (D.south);
  \draw[flow=concrete] (P.south |- S.north) -- (P.south);
  \draw[flow=ink] (G.south) to[out=-90, in=0] ++(-0.25,-0.55)
                  to[out=180, in=180, looseness=1.6] ++(0,0.3)
                  to[out=0, in=90] (A2.north);
  \draw[flow=ink] (A2.east) -- +(0.45,0) node[right, text=soft, inner sep=1pt] {\dots};

  \node[box=muted, dashed, anchor=west] (L) at ($(r1.east -| bus)+(0.72,-0.25)$)
    {\ann{a6}with\\embodied AI};
  \draw[muted, dashed, line width=0.6pt] (L.west -| bus) -- node[above, note, yshift=1pt] {later} (L.west);

  \foreach \n/\c/\l/\o in {D/abstract/D\kern-0.6pt$_2$/0pt, E/ink/E/1.6pt,
                            F/muted/D\kern-0.6pt$_1$/0pt, A2/ink/A/0pt}
    \node[tag=\c] (tag-\n) at ($(\n.north west)+(-5pt-\o,5pt+\o)$) {\l};

  \draw[decorate, decoration={brace, mirror, amplitude=4pt}, line width=0.6pt, draw=soft]
    ($(r3.south west)+(0,-0.1)$) -- ($(r3.south east)+(0,-0.1)$)
    node[midway, below=6pt, note] (n6) {\ann{a6}augmentation increasingly optimised};
  \node[note, anchor=south, yshift=5pt] (n7) at (E.north |- tag-E.north)
    {\ann{a7}AI capabilities and impact\\expand; asymmetries remain};
  \node[note, anchor=south, yshift=4pt] at (G.north)
    {\ann{a9}cultural awareness of\\embodied and\\unembodied AI};
  \coordinate (mGA) at ($(G.south)!0.5!(A2.north)$);
  \node[note, anchor=west, align=left] at ($(mGA)+(0.3,0)$)
    {\ann{a10}emergentism\\in place of\\reductionism};

  \node[draw=soft, dashed, line width=0.6pt, rounded corners=8pt, inner sep=8pt,
        fit=(F)(tag-F)(Pout)(E)(tag-E)(n7)(P)(D)(S)(L)(n6)] (K) {};
  \node[note, anchor=south west, font=\scriptsize\itshape] at ($(K.north west)+(0.2,1pt)$)
    {Encapsulated knowledge};
  \node[note, fill=white, inner sep=2pt, anchor=south, yshift=2pt] at (K.east |- D.east)
    {\ann{a8}new\\institutions};
\end{tikzpicture}  %
  \caption{The polycritical method in the near term (about 5--15 years). The short-term workflow of \figref{workflow}, combined with activities I--IV of \figref{taxonomy}, becomes encapsulated knowledge, and collaboration with AI (D$_2$) concentrates on conjecture, proof and refutation (V, VI). Asymmetric acceleration (E) persists. Four configurations of people (a6.1--a6.4), with and without augmentation and with and without AI, feed both stages, and embodied AI may follow. New knowledge from either route returns to consensus knowledge (A), and the cycle repeats. Annotations a6--a10 continue those of \figref{workflow}.}
  \label{fig:nearterm}
\end{figure}

The short-term workflow will not stay short-term.
Any projection beyond it will date quickly, so I offer one here as a reference point to be revised, not a forecast to be defended.
Figure~\ref{fig:nearterm} sketches the polycritical method over the next five to fifteen years.
\par Its central move is the one traced in Section~\ref{sec:history}.
The whole of today's workflow, crossed with activities \tx{I--IV}, becomes \emph{encapsulated knowledge}, a layer of reliable practice that people use without re-deriving, as they now use computer algebra.
Collaboration with AI then concentrates on conjecture, proof and refutation (\tx{V--VI}), and the traditional route (D$_1$) keeps its place.
AI's capabilities and impact expand, but the asymmetries of Section~\ref{sec:workflow} remain (a7), so asymmetric acceleration (E) persists as a branch rather than disappearing.
\par The figure also adds an axis that \figref{workflow} leaves implicit, namely who does the work and with what augmentation (a6).
All four configurations already exist: people working alone (a6.1) or with augmentation (a6.2), and either of these with AI (a6.3, a6.4).
Today, however, all augmentation is external.
People think with computers through screens and keyboards, much as Licklider~\cite{licklider1960} and Engelbart~\cite{engelbart1962} envisaged more than sixty years ago.
What is coming is augmentation increasingly optimized for the person who uses it, as in wearable interfaces whose decoders improve when personalized~\cite{kaifosh2025}.
Direct neural augmentation is one option among several, and it has decades of research behind it.
Brain--computer communication was proposed in the 1970s~\cite{vidal1973}, became an established field by the turn of the century~\cite{wolpaw2002}, and has since let people with paralysis control devices, write and speak~\cite{hochberg2006,willett2021,willett2023}.
Its pace is now accelerating.
Implanted interfaces reached 67 trial participants between 1998 and 2023~\cite{patrickkrueger2025state} and an estimated 150 by mid-2026~\cite{hamzelou2026trials}, backed by large private investment in neural interfaces~\cite{zeff2025neuralink,bellan2026merge,dina2026precision} and national industrial policy~\cite{miit2025bci,tong2026neuracle}.
The figure is conditional on these trends holding, so that optimized, and possibly neural, augmentation becomes available in a6.2 and a6.4.
Each configuration feeds both the encapsulated workflow and collaboration in \tx{V--VI}, and a6.1, with neither augmentation nor AI, remains a full participant, as the traditional route does today.
Embodied AI may later add further configurations, and a cultural awareness of the difference between embodied and unembodied AI will matter for how knowledge is acquired (a9).
\par Two further annotations mark where this essay stops.
The first is the pressure for new institutions (a8).
Finding the Goldilocks zone is not a problem for science alone.
The same question arises in technology, climate, culture, politics, the economy, education, mental health and medicine.
Together they form the Universal Goldilocks Problem introduced in Section~\ref{sec:proposals}.
The thought experiments there sketch how it might be taken up, and I leave its fuller treatment for future work.
The second is the return to consensus knowledge (a10), which closes the cycle as in \figref{workflow}, and where I expect emergentist accounts increasingly to take the place of reductionist ones.
I state this as a hypothesis, not an argument.
\subsection{Limits and open questions}\label{sec:limits}
The method has limits that I can name but not resolve here.
Mathematics is likely to remain the leading indicator.
Because its results can be checked formally, it meets each boundary of the zone first, as the Riemann case shows, and physics would do well to watch it closely.
The same questions arise wherever judgement is exercised over the work of others, as in grant review, mentoring and management.
The Acknowledgement Rule applies to institutions as well as authors, and Proposal~\ref{prop:funding} applies the taxonomy to how funders disclose their own use of AI, but neither has been tested in grant review, mentoring or management.
\par Most fundamentally, the method assumes that AI complements human understanding.
Three scenarios would test that assumption.
In the first, AI is superior to people in select domains, which is arguably the present state of affairs.
In the second, it is superior in all functional domains.
In the third, it is no different from people in kind, but faster.
The workflow is designed for the first.
Under the second, a human foundation would become a matter of value rather than of necessity, and under the third, the question would become one of pace rather than of capacity.
Whether these scenarios can ever be told apart objectively, from inside any one of them, is itself an open question.
Nor can the zone be secured by decree.
Appendix~\ref{app:certification} argues that enforcing it by certification would be neither feasible nor desirable.
The method also leaves at least four questions open.
\begin{enumerate}[label=(\roman*),itemsep=1pt,topsep=3pt]
  \item How can the boundaries of the zone be measured, for a person, a task or a cohort?
  \item Which configurations of people, augmentation and AI (\figref{nearterm}) preserve the human foundation, and which erode it?
  \item When does AI's record in conjecture and proof (\tx{V}) justify moving that activity into encapsulated knowledge?
  \item Who decides where the zone lies, and how are both the sceptical and the enthusiastic heard? The \hyperref[ex:debate]{revived debate societies} of Proposal~\ref{prop:culture} are one untested answer.
\end{enumerate}
The method is a reference point that will date, and its purpose is to be refuted and replaced by a better one.
\begin{figure}[t!]
\vspace{-4pt}
\begin{keybox}{box:conclusion}{Designing the balance}
  \keyline{Premise}{AI lowers the cost of reaching abstraction without the concrete work that has always gone with it.}
  \keyline{Argument}{The polycritical method is one design for the balance this requires, with a human foundation first, credit that follows what AI did, with responsibility kept human, and teaching that runs the full cycle, sustained by structures from funding to culture.}
  \keyline{Punchline}{The same problem arises well beyond science, as the Universal Goldilocks Problem.}
\end{keybox}
\vspace{-14pt}
\end{figure}
\section{Conclusion}\label{sec:conclusion}
AI lowers the cost of reaching abstraction without the concrete work that has always gone with it (Box~\ref{box:conclusion}).
Earlier technologies relocated that work slowly enough for the balance between the two movements to adjust by itself.
AI does not, so the balance must be made explicit and designed.
The polycritical method is one such design: a human foundation before acceleration, credit that follows what AI did, with responsibility kept human, and teaching that runs the full cycle between the concrete and the abstract.
Its three components set the boundaries of a Goldilocks zone that will move, and they are offered in order to be moved.
The method also needs structures to sustain it, in funding, academia, presentation, policy and culture.
Institutions that ask researchers to disclose their use of AI should disclose their own, and this essay documents its own making in the same way.
\par Whether one sees a forest or its trees depends on where one stands.
AI lets us see more of the forest, and faster, than ever before.
The task is to keep walking among the trees, so that we understand what we see.
The same task, of finding the zone in which a powerful technology serves human understanding rather than replacing it, arises well beyond science.
I have called it the Universal Goldilocks Problem, and sketched how a think tank and revived debate societies might take it up, so that people rather than AI labs steer its solution.
I hope to develop it further.
Until then, I offer the method here as a reference point, and invite its refutation.
\section*{Acknowledgements}
I thank Hajk Droost and Eleanor Hamilton for supportive and enlightening discussions.
\par This work was supported by a Royal Society University Research Fellowship (URF\textbackslash R1\textbackslash 211451).
\par\emph{AI use.} I used Claude Code to transcribe voice recordings, to draft, restructure and revise the text, and to check citations and claims.
These are activities \tx{I}, \tx{III} and \tx{IV} of Section~\ref{sec:taxonomy}, and no AI contributed to conjecture, proof or refutation (\tx{V--VI}).
The process is described in the example ``How this essay was made'' in Section~\ref{sec:proposals}.
I take full responsibility for the content.
\appendix
\section{Could the zone be enforced by certification?}\label{app:certification}
One response to the problem of this essay would be to enforce the Goldilocks zone rather than find it.
A degree or certification could, for example, be required before a person may use AI, as licences are required to practise medicine or to drive.
I argue that such a scenario is unlikely, and that where it could be made to work it would be undesirable.
\par Licensing works where an activity depends on resources or institutions that can refuse access: hospitals, registers, roads.
General-purpose AI is different.
Capable models can be run on consumer hardware, and the techniques for training and adapting them are widely published, so a certificate would bind only those who chose to comply.
\par The incentives make compliance unstable.
Any group, institution or state that declined to require certification would gain the full benefit of the technology while others restricted themselves.
Unilateral restraint is therefore a losing strategy, and a coordinated regime would face constant incentives to defect, as in a prisoner's dilemma.
To be effective, certification would therefore have to prevent uncertified people from developing and running AI for themselves.
That would require a worldwide prohibition on the general-purpose computing technology that makes amateur AI development possible.
Such a prohibition would be a significant technological regression, which would harm far more than it protected and would itself be dystopian.
\par The Goldilocks zone cannot, then, be imposed from outside.
It has to be found from within practice, by people who understand both the work and the tools, and revised as both change.
That is the role the polycritical method is designed to play.
\bibliographystyle{unsrtnat}
\bibliography{refs}

\begin{thebibliography}{153}
\providecommand{\natexlab}[1]{#1}
\providecommand{\url}[1]{\texttt{#1}}
\expandafter\ifx\csname urlstyle\endcsname\relax
  \providecommand{\doi}[1]{doi: #1}\else
  \providecommand{\doi}{doi: \begingroup \urlstyle{rm}\Url}\fi

\bibitem[Schwartz(2026{\natexlab{a}})]{schwartz2026vibe}
Matthew~D. Schwartz.
\newblock Vibe physics: The {AI} grad student.
\newblock Guest post, Anthropic, March 2026{\natexlab{a}}.
\newblock URL \url{https://www.anthropic.com/research/vibe-physics}.
\newblock Accessed 2026-12-19.

\bibitem[Schwartz(2026{\natexlab{b}})]{schwartz2026csudakov}
Matthew~D. Schwartz.
\newblock Resummation of the {C}-parameter {S}udakov shoulder using effective
  field theory, 2026{\natexlab{b}}.
\newblock URL \url{https://arxiv.org/abs/2601.02484}.

\bibitem[Tao(2025)]{tao2025erdos}
Terence Tao.
\newblock The story of {E}rd{\H{o}}s problem \#1026.
\newblock What's new (blog), December 2025.
\newblock URL
  \url{https://terrytao.wordpress.com/2025/12/08/the-story-of-erdos-problem-126/}.
\newblock See also the community wiki at
  https://github.com/teorth/erdosproblems/wiki. Accessed 2026-12-19.

\bibitem[{The Royal Society}(2026)]{royalsociety2026maths}
{The Royal Society}.
\newblock Mathematics in the age of {AI}: Summary note of a meeting held on 29
  october 2026.
\newblock Technical Report DES9653, The Royal Society, November 2026.
\newblock URL
  \url{https://royalsociety.org/news-resources/publications/2026/mathematics-in-the-age-of-ai/}.
\newblock Meeting organised by J. Keating and B. Green. CC BY 4.0. Accessed
  2026-12-19.

\bibitem[Reisinger et~al.(2026)Reisinger, Bearon, Bloom, Gaskell, Leslie, and
  Siganporia]{ams_whitepaper2026}
Christoph Reisinger, Rachel Bearon, Thomas Bloom, Jennifer Gaskell, David
  Leslie, and Zubin Siganporia.
\newblock The mathematical sciences in an {AI}-enabled world: Opportunities,
  risks, and community needs.
\newblock Technical report, Academy for the Mathematical Sciences, November
  2026.
\newblock White paper, 17 November 2026. CC BY-NC-ND 4.0.

\bibitem[Alper et~al.(2026)Alper, Barany, Chavarri~Villarello, Dahmen, Dean,
  Ganapathy, Harris, Holmes, Jamnik, Kelk, Kra, Martin, Naskr{\k{e}}cki,
  Ochigame, Portegies, and Schmitt]{leiden2026}
Jarod Alper, Michael Barany, Alain Chavarri~Villarello, Sander Dahmen, Walter
  Dean, Karthik Ganapathy, Michael Harris, David Holmes, Mateja Jamnik, Steven
  Kelk, Bryna Kra, Ursula Martin, Bartosz Naskr{\k{e}}cki, Rodrigo Ochigame,
  Jim Portegies, and Johannes Schmitt.
\newblock Leiden declaration on artificial intelligence and mathematics, 2026.
\newblock URL \url{https://arxiv.org/abs/2609.35334}.
\newblock Endorsed by the IMU; signable at leidendeclaration.ai.

\bibitem[Berman et~al.(2023)Berman, Chubb, and Williams]{berman2023}
Glen Berman, Jennifer Chubb, and Kate Williams.
\newblock The use of artificial intelligence in science, technology,
  engineering, and medicine.
\newblock Report prepared for the royal society, The Royal Society, London, May
  2023.
\newblock URL
  \url{https://royalsociety.org/-/media/policy/projects/science-in-the-age-of-ai/science-ai-taxonomy-report.pdf}.

\bibitem[{American Physical Society}(2026)]{aps2026policy}
{American Physical Society}.
\newblock Appropriate use of {AI} tools.
\newblock APS Journals, author policy, 2026.
\newblock URL \url{https://journals.aps.org/authors/appropriate-use-ai-tools}.
\newblock Updated June 2026. Accessed 2026-12-19.

\bibitem[{IOP Publishing}(2026)]{iop2026policy}
{IOP Publishing}.
\newblock Generative {AI} tools.
\newblock IOP Publishing Support, 2026.
\newblock URL
  \url{https://publishingsupport.iopscience.iop.org/questions/generative-ai-tools/}.
\newblock Accessed 2026-12-19.

\bibitem[{CERN Courier}(2026)]{cerncourier2026arxiv}
{CERN Courier}.
\newblock {arXiv}'s one-strike rule on {AI}.
\newblock CERN Courier, July 2026.
\newblock URL \url{https://cerncourier.com/a/arxivs-one-strike-rule-on-ai/}.
\newblock Accessed 2026-12-19.

\bibitem[{Association for Human Mathematics}(2026)]{ahmath2026}
{Association for Human Mathematics}.
\newblock Association for human mathematics, 2026.
\newblock URL \url{https://www.ahmath.org}.
\newblock Founded September 2026. Accessed 2026-12-19.

\bibitem[Il'enkov(1982)]{ilenkov1982}
Evald~V. Il'enkov.
\newblock \emph{The Dialectics of the Abstract and the Concrete in {Marx's}
  {Capital}}.
\newblock Progress Publishers, Moscow, 1982.
\newblock Translated by S. Kuzyakov. Original work published 1960.

\bibitem[Messeri and Crockett(2024)]{messeri2024}
Lisa Messeri and M.~J. Crockett.
\newblock Artificial intelligence and illusions of understanding in scientific
  research.
\newblock \emph{Nature}, 627\penalty0 (8002):\penalty0 49--58, 2024.
\newblock \doi{10.1038/s41586-024-07146-0}.

\bibitem[Zomorodi(2026)]{zomorodi2026goldilocks}
Manoush Zomorodi.
\newblock What if {AI} goes right?
\newblock TED Radio Hour, NPR. Broadcast 18 December 2026; transcript, December
  2026.
\newblock URL \url{https://www.npr.org/transcripts/nx-s1-6081532}.
\newblock Host's closing segment; interview with Scott Phoenix.

\bibitem[Thais et~al.(2026)Thais, Hashimoto, Berman, Inack, Howard, Kasieczka,
  Maiti, Merz, and Toledo]{Thais2026}
Savannah Thais, Koji Hashimoto, David~S. Berman, Estelle Inack, Jessica~N.
  Howard, Gregor Kasieczka, Anindita Maiti, Garrett~W. Merz, and Javier Toledo.
\newblock {AI} and the research-education environment of physics, 2026.
\newblock URL \url{https://arxiv.org/abs/2605.03185}.

\bibitem[{Institute of Physics}(2025)]{IOP2025}
{Institute of Physics}.
\newblock Physics and {AI}: A physics community perspective.
\newblock Technical report, Institute of Physics, London, March 2025.
\newblock URL
  \url{https://www.iop.org/sites/default/files/2025-03/Physics-and-AI-A-physics-community-perspective.pdf}.
\newblock Accessed 2026-12-19.

\bibitem[{Martingale Foundation}(2026)]{martingale2026}
{Martingale Foundation}.
\newblock Mathematics in the age of {AI}: The impact on postgraduate
  experience.
\newblock Briefing note, Martingale Foundation, October 2026.
\newblock Survey of 262 mathematicians. URL to be added.

\bibitem[Krenn et~al.(2022)Krenn, Pollice, Guo, Aldeghi, Cervera-Lierta,
  Friederich, dos Passos~Gomes, H{\"a}se, Jinich, Nigam, Yao, and
  Aspuru-Guzik]{krenn2022}
Mario Krenn, Robert Pollice, Si~Yue Guo, Matteo Aldeghi, Alba Cervera-Lierta,
  Pascal Friederich, Gabriel dos Passos~Gomes, Florian H{\"a}se, Adrian Jinich,
  AkshatKumar Nigam, Zhenpeng Yao, and Al{\'a}n Aspuru-Guzik.
\newblock On scientific understanding with artificial intelligence.
\newblock \emph{Nature Reviews Physics}, 4\penalty0 (12):\penalty0 761--769,
  2022.
\newblock \doi{10.1038/s42254-022-00518-3}.

\bibitem[Piochi(2026)]{piochi2026}
Luiz~Felipe Piochi.
\newblock Credit where credit is due: A taxonomy of {AI} contributions to
  scientific discovery and recommendations for authorship policy.
\newblock In \emph{ICML 2026 Workshop: AI for Science: AI Scientists -- Tools,
  Co-authors, or Founders?}, 2026.
\newblock URL \url{https://openreview.net/forum?id=siD2eKSsYy}.
\newblock Position paper. Accessed 2026-12-19.

\bibitem[Khalifa and Albadawy(2024)]{khalifa2024}
Mohamed Khalifa and Mona Albadawy.
\newblock Using artificial intelligence in academic writing and research: An
  essential productivity tool.
\newblock \emph{Computer Methods and Programs in Biomedicine Update},
  5:\penalty0 100145, 2024.
\newblock \doi{10.1016/j.cmpbup.2024.100145}.

\bibitem[Suchikova et~al.(2026)Suchikova, Tsybuliak, Teixeira~da Silva, and
  Nazarovets]{suchikova2026gaidet}
Yana Suchikova, Natalia Tsybuliak, Jaime~A. Teixeira~da Silva, and Serhii
  Nazarovets.
\newblock {GAIDeT} ({Generative AI Delegation Taxonomy}): A taxonomy for humans
  to delegate tasks to generative artificial intelligence in scientific
  research and publishing.
\newblock \emph{Accountability in Research}, 33\penalty0 (3):\penalty0 2544331,
  2026.
\newblock \doi{10.1080/08989621.2025.2544331}.

\bibitem[Fyfe et~al.(2014)Fyfe, McNeil, Son, and Goldstone]{Fyfe2014}
Emily~R. Fyfe, Nicole~M. McNeil, Ji~Y. Son, and Robert~L. Goldstone.
\newblock Concreteness fading in mathematics and science instruction: A
  systematic review.
\newblock \emph{Educational Psychology Review}, 26\penalty0 (1):\penalty0
  9--25, 2014.
\newblock \doi{10.1007/s10648-014-9249-3}.
\newblock URL \url{https://pc.cogs.indiana.edu/?p=885}.

\bibitem[Davydov(1990)]{davydov1990}
Vasily~V. Davydov.
\newblock \emph{Types of Generalization in Instruction: Logical and
  Psychological Problems in the Structuring of School Curricula}, volume~2 of
  \emph{Soviet Studies in Mathematics Education}.
\newblock National Council of Teachers of Mathematics, Reston, VA, 1990.
\newblock Translated by J. Teller. Original work published 1972.

\bibitem[Roth and Hwang(2006)]{roth2006}
Wolff-Michael Roth and SungWon Hwang.
\newblock Does mathematical learning occur in going from concrete to abstract
  or in going from abstract to concrete?
\newblock \emph{Journal of Mathematical Behavior}, 25\penalty0 (4):\penalty0
  334--344, 2006.
\newblock \doi{10.1016/j.jmathb.2006.11.006}.

\bibitem[{Plato}(c.\ 370 BCE)]{Plato_Phaedrus}
{Plato}.
\newblock \emph{Phaedrus}.
\newblock Project Gutenberg, c.\ 370 BCE.
\newblock URL \url{https://www.gutenberg.org/ebooks/1636}.
\newblock eBook \#1636. Accessed 2026-12-19.

\bibitem[Ong(2012)]{ong2012}
Walter~J. Ong.
\newblock \emph{Orality and Literacy: The Technologizing of the Word}.
\newblock Routledge, London, 30th anniversary edition, 2012.
\newblock ISBN 978-0-415-53838-1.
\newblock URL
  \url{https://www.routledge.com/Orality-and-Literacy-30th-Anniversary-Edition/Ong/p/book/9780415538381}.
\newblock With additional chapters by John Hartley.

\bibitem[Eisenstein(1979)]{eisenstein1979}
Elizabeth~L. Eisenstein.
\newblock \emph{The Printing Press as an Agent of Change: Communications and
  Cultural Transformations in Early-Modern Europe}.
\newblock Cambridge University Press, Cambridge, 1979.
\newblock URL
  \url{https://www.cambridge.org/core/books/printing-press-as-an-agent-of-change/7DC19878AB937940DE13075FE839BDBA}.

\bibitem[Grier(2005)]{grier2005}
David~Alan Grier.
\newblock \emph{When Computers Were Human}.
\newblock Princeton University Press, Princeton, NJ, 2005.
\newblock ISBN 0-691-09157-9.

\bibitem[Hearn(2005)]{hearn2005}
Anthony~C. Hearn.
\newblock {REDUCE}: The first forty years.
\newblock In Andreas Dolzmann, Andreas Seidl, and Thomas Sturm, editors,
  \emph{Algorithmic Algebra and Logic: Proceedings of the A3L 2005, April 3--6,
  Passau, Germany}, pages 19--24. Books on Demand, Norderstedt, 2005.
\newblock URL \url{https://reduce-algebra.sourceforge.io/reduce40.pdf}.
\newblock Accessed 2026-12-19.

\bibitem[{CERN}(2021)]{cern2021veltman}
{CERN}.
\newblock Martinus justinus godefriedus {Veltman} (1931--2021).
\newblock CERN obituary, 2021.
\newblock URL
  \url{https://home.cern/martinus-justinus-godefriedus-veltman-1931-2021/}.

\bibitem[Corless et~al.(2025)Corless, Norman, Recio, Turkel, and
  Watt]{corless2025}
Robert~M. Corless, Arthur~C. Norman, Tom{\'a}s Recio, William~J. Turkel, and
  Stephen~M. Watt.
\newblock Symbolic mathematical computation 1965--1975: The emergence of a
  discipline, 2025.
\newblock URL \url{https://arxiv.org/abs/2501.16457}.

\bibitem[Bainbridge(1983)]{bainbridge1983}
Lisanne Bainbridge.
\newblock Ironies of automation.
\newblock \emph{Automatica}, 19\penalty0 (6):\penalty0 775--779, 1983.
\newblock \doi{10.1016/0005-1098(83)90046-8}.

\bibitem[Kahneman(2011)]{kahneman2011}
Daniel Kahneman.
\newblock \emph{Thinking, Fast and Slow}.
\newblock Farrar, Straus and Giroux, New York, 2011.
\newblock ISBN 978-0-374-27563-1.

\bibitem[{Lean FRO} and {Mathlib Initiative}(2026)]{leanfro2026rh}
{Lean FRO} and {Mathlib Initiative}.
\newblock Lean verification of the {Riemann} {Hypothesis}.
\newblock Lean community blog, November 2026.
\newblock URL
  \url{https://leanprover-community.github.io/blog/posts/riemann-hypothesis/}.
\newblock Joint statement, 21 November 2026.

\bibitem[Fukui(2026)]{fukui2026referee}
Hiroki Fukui.
\newblock The referee was right, and so was {Lean}: Proof, peer review, and the
  machine, 1665--2026, 2026.

\bibitem[Constantin(2026)]{constantin2026tnw}
Ana~Maria Constantin.
\newblock Lean and {Mathlib} certify {Alp\"oge}'s {Claude}-assisted {Riemann}
  hypothesis proof.
\newblock The Next Web, November 2026.
\newblock URL
  \url{https://thenextweb.com/news/lean-mathlib-certify-riemann-hypothesis-proof-alpoge-claude}.
\newblock 23 November 2026.

\bibitem[Castelvecchi(2026)]{castelvecchi2026rh}
Davide Castelvecchi.
\newblock Mathematicians astounded by {AI} and human-written proofs of iconic
  {Riemann} hypothesis.
\newblock \emph{Nature}, 660:\penalty0 13--14, 2026.
\newblock \doi{10.1038/d41586-026-03812-7}.
\newblock News, 20 November 2026; updated 23 November 2026.

\bibitem[Banks(2026)]{banks2026alpoge}
William~D. Banks.
\newblock The {Alp\"oge--Claude} proof of the {Riemann} hypothesis, 2026.

\bibitem[Joseph(2011)]{joseph2011}
George~Gheverghese Joseph.
\newblock \emph{The Crest of the Peacock: Non-European Roots of Mathematics}.
\newblock Princeton University Press, Princeton, NJ, 3rd edition, 2011.
\newblock ISBN 978-0-691-13526-7.
\newblock URL
  \url{https://press.princeton.edu/books/paperback/9780691135267/the-crest-of-the-peacock}.

\bibitem[Rochberg(2004)]{rochberg2004}
Francesca Rochberg.
\newblock \emph{The Heavenly Writing: Divination, Horoscopy, and Astronomy in
  {Mesopotamian} Culture}.
\newblock Cambridge University Press, Cambridge, 2004.
\newblock \doi{10.1017/CBO9780511617409}.

\bibitem[Plofker(2009)]{plofker2009}
Kim Plofker.
\newblock \emph{Mathematics in {India}}.
\newblock Princeton University Press, Princeton, 2009.
\newblock \doi{10.1515/9781400834075}.

\bibitem[Sivin(2009)]{sivin2009}
Nathan Sivin.
\newblock \emph{Granting the Seasons: The {Chinese} Astronomical Reform of
  1280, With a Study of Its Many Dimensions and a Translation of Its Records}.
\newblock Sources and Studies in the History of Mathematics and Physical
  Sciences. Springer, New York, 2009.
\newblock ISBN 978-0-387-78955-2.
\newblock \doi{10.1007/978-0-387-78956-9}.

\bibitem[Saliba(2007)]{saliba2007}
George Saliba.
\newblock \emph{Islamic Science and the Making of the European Renaissance}.
\newblock Transformations: Studies in the History of Science and Technology.
  MIT Press, Cambridge, MA, 2007.
\newblock ISBN 978-0-262-19557-7.

\bibitem[Smith(2015)]{smith2015}
A.~Mark Smith.
\newblock \emph{From Sight to Light: The Passage from Ancient to Modern
  Optics}.
\newblock University of Chicago Press, Chicago, 2015.
\newblock ISBN 978-0-226-17476-1.

\bibitem[Poskett(2022)]{poskett2022}
James Poskett.
\newblock \emph{Horizons: A Global History of Science}.
\newblock Viking, London, 2022.
\newblock ISBN 978-0-241-39409-0.
\newblock URL \url{https://wrap.warwick.ac.uk/152099/}.

\bibitem[Andersen and Hepburn(2026)]{sep_method}
Hanne Andersen and Brian Hepburn.
\newblock Scientific method.
\newblock In Edward~N. Zalta and Uri Nodelman, editors, \emph{The Stanford
  Encyclopedia of Philosophy}. Metaphysics Research Lab, Stanford University,
  2026.
\newblock URL \url{https://plato.stanford.edu/entries/scientific-method/}.
\newblock Accessed 2026-12-19.

\bibitem[Gould(1996)]{gould1996}
Stephen~Jay Gould.
\newblock \emph{The Mismeasure of Man}.
\newblock W. W. Norton, New York, revised and expanded edition, 1996.
\newblock ISBN 978-0-393-31425-0.

\bibitem[Kevles(1985)]{kevles1985}
Daniel~J. Kevles.
\newblock \emph{In the Name of Eugenics: Genetics and the Uses of Human
  Heredity}.
\newblock Alfred A. Knopf, New York, 1985.

\bibitem[Proctor(1988)]{proctor1988}
Robert~N. Proctor.
\newblock \emph{Racial Hygiene: Medicine Under the Nazis}.
\newblock Harvard University Press, Cambridge, MA, 1988.
\newblock ISBN 0-674-74578-7.

\bibitem[Saini(2017)]{saini2017}
Angela Saini.
\newblock \emph{Inferior: How Science Got Women Wrong and the New Research
  That's Rewriting the Story}.
\newblock Beacon Press, Boston, 2017.
\newblock ISBN 978-0-8070-7170-0.

\bibitem[Schiebinger(1999)]{schiebinger1999}
Londa Schiebinger.
\newblock \emph{Has Feminism Changed Science?}
\newblock Harvard University Press, Cambridge, MA, 1999.
\newblock ISBN 0-674-38113-0.

\bibitem[Harding(1986)]{harding1986}
Sandra Harding.
\newblock \emph{The Science Question in Feminism}.
\newblock Cornell University Press, Ithaca, NY, 1986.
\newblock ISBN 0-8014-9363-3.

\bibitem[Haraway(1988)]{haraway1988}
Donna Haraway.
\newblock Situated knowledges: The science question in feminism and the
  privilege of partial perspective.
\newblock \emph{Feminist Studies}, 14\penalty0 (3):\penalty0 575--599, 1988.
\newblock \doi{10.2307/3178066}.
\newblock URL \url{https://philarchive.org/archive/HARSKT}.

\bibitem[Kuhn(2012)]{kuhn2012}
Thomas~S. Kuhn.
\newblock \emph{The Structure of Scientific Revolutions}.
\newblock University of Chicago Press, Chicago, 50th anniversary edition, 2012.
\newblock ISBN 978-0-226-45812-0.
\newblock \doi{10.7208/chicago/9780226458144.001.0001}.
\newblock With an introductory essay by Ian Hacking.

\bibitem[Smaldino and McElreath(2016)]{smaldino2016}
Paul~E. Smaldino and Richard McElreath.
\newblock The natural selection of bad science.
\newblock \emph{Royal Society Open Science}, 3\penalty0 (9):\penalty0 160384,
  2016.
\newblock \doi{10.1098/rsos.160384}.

\bibitem[{Open Science Collaboration}(2015)]{osc2015}
{Open Science Collaboration}.
\newblock Estimating the reproducibility of psychological science.
\newblock \emph{Science}, 349\penalty0 (6251):\penalty0 aac4716, 2015.
\newblock \doi{10.1126/science.aac4716}.

\bibitem[{AIP National Task Force to Elevate African American Representation in
  Undergraduate Physics \& Astronomy (TEAM-UP)}(2020)]{aip2020teamup}
{AIP National Task Force to Elevate African American Representation in
  Undergraduate Physics \& Astronomy (TEAM-UP)}.
\newblock The time is now: Systemic changes to increase {African Americans}
  with bachelor's degrees in physics and astronomy.
\newblock Technical report, American Institute of Physics, College Park, MD,
  2020.
\newblock URL \url{https://www.aip.org/stem-inclusion/team-up-project}.
\newblock Accessed 2026-12-19.

\bibitem[{Institute of Physics} et~al.(2019){Institute of Physics}, {Royal
  Astronomical Society}, and {Royal Society of Chemistry}]{iop2019lgbt}
{Institute of Physics}, {Royal Astronomical Society}, and {Royal Society of
  Chemistry}.
\newblock Exploring the workplace for {LGBT+} physical scientists.
\newblock Technical report, Institute of Physics, Royal Astronomical Society
  and Royal Society of Chemistry, London, June 2019.
\newblock URL
  \url{https://www.iop.org/sites/default/files/2019-06/exploring-the-workplace-for-lgbt-physical-scientists.pdf}.
\newblock Accessed 2026-12-19.

\bibitem[Merton(1968)]{merton1968}
Robert~K. Merton.
\newblock The {Matthew} effect in science.
\newblock \emph{Science}, 159\penalty0 (3810):\penalty0 56--63, 1968.
\newblock \doi{10.1126/science.159.3810.56}.

\bibitem[Rossiter(1993)]{rossiter1993}
Margaret~W. Rossiter.
\newblock The {Matthew Matilda} effect in science.
\newblock \emph{Social Studies of Science}, 23\penalty0 (2):\penalty0 325--341,
  1993.
\newblock \doi{10.1177/030631293023002004}.

\bibitem[Sobel(2016)]{sobel2016}
Dava Sobel.
\newblock \emph{The Glass Universe: How the Ladies of the {Harvard Observatory}
  Took the Measure of the Stars}.
\newblock Viking, New York, 2016.
\newblock ISBN 978-0-670-01695-2.

\bibitem[Leavitt and Pickering(1912)]{leavitt1912}
Henrietta~S. Leavitt and Edward~C. Pickering.
\newblock Periods of 25 variable stars in the {Small Magellanic Cloud}.
\newblock \emph{Harvard College Observatory Circular}, 173:\penalty0 1--3,
  1912.
\newblock URL
  \url{https://ui.adsabs.harvard.edu/abs/1912HarCi.173....1L/abstract}.
\newblock ADS bibcode 1912HarCi.173....1L.

\bibitem[Rubin and Ford(1970)]{rubin1970}
Vera~C. Rubin and W.~Kent Ford, Jr.
\newblock Rotation of the {Andromeda Nebula} from a spectroscopic survey of
  emission regions.
\newblock \emph{Astrophysical Journal}, 159:\penalty0 379, 1970.
\newblock \doi{10.1086/150317}.
\newblock URL
  \url{https://ui.adsabs.harvard.edu/abs/1970ApJ...159..379R/abstract}.

\bibitem[Rubin et~al.(1980)Rubin, Ford, and Thonnard]{rubin1980}
Vera~C. Rubin, W.~Kent Ford, Jr., and Norbert Thonnard.
\newblock Rotational properties of 21 {Sc} galaxies with a large range of
  luminosities and radii, from {NGC} 4605 ({R} = 4 kpc) to {UGC} 2885 ({R} =
  122 kpc).
\newblock \emph{Astrophysical Journal}, 238:\penalty0 471--487, 1980.
\newblock \doi{10.1086/158003}.
\newblock URL \url{https://ui.adsabs.harvard.edu/abs/10.1086/158003/abstract}.

\bibitem[Bertone and Hooper(2018)]{bertone2018}
Gianfranco Bertone and Dan Hooper.
\newblock History of dark matter.
\newblock \emph{Reviews of Modern Physics}, 90\penalty0 (4):\penalty0 045002,
  2018.
\newblock \doi{10.1103/RevModPhys.90.045002}.
\newblock URL \url{https://arxiv.org/abs/1605.04909}.

\bibitem[Rubin(1989)]{aip1989rubin}
Vera Rubin.
\newblock Oral history interview with {Vera} {Rubin}, by {Alan} {Lightman}.
\newblock American Institute of Physics, Niels Bohr Library \& Archives, 1989.
\newblock URL \url{https://www.aip.org/history/oral-history-vera-rubin}.

\bibitem[Rubin(2011)]{rubin2011}
Vera~C. Rubin.
\newblock An interesting voyage.
\newblock \emph{Annual Review of Astronomy and Astrophysics}, 49:\penalty0
  1--28, 2011.
\newblock \doi{10.1146/annurev-astro-081710-102545}.

\bibitem[Randall(2017)]{randall2017}
Lisa Randall.
\newblock Why {Vera} {Rubin} deserved a {Nobel}.
\newblock The New York Times, January 2017.
\newblock URL
  \url{https://www.nytimes.com/2017/01/04/opinion/why-vera-rubin-deserved-a-nobel.html}.
\newblock 4 January 2017.

\bibitem[Hao et~al.(2026)Hao, Xu, Li, and Evans]{hao2025}
Qianyue Hao, Fengli Xu, Yong Li, and James Evans.
\newblock Artificial intelligence tools expand scientists' impact but contract
  science's focus.
\newblock \emph{Nature}, 649:\penalty0 1237--1243, 2026.
\newblock \doi{10.1038/s41586-025-09922-y}.

\bibitem[Kusumegi et~al.(2025)Kusumegi, Yang, Ginsparg, de~Vaan, Stuart, and
  Yin]{kusumegi2025}
Keigo Kusumegi, Xinyu Yang, Paul Ginsparg, Mathijs de~Vaan, Toby Stuart, and
  Yian Yin.
\newblock Scientific production in the era of large language models.
\newblock \emph{Science}, 390\penalty0 (6779):\penalty0 1240--1243, 2025.
\newblock \doi{10.1126/science.adw3000}.

\bibitem[Liang et~al.(2024)Liang, Izzo, Zhang, Lepp, Cao, Zhao, Chen, Ye, Liu,
  Huang, McFarland, and Zou]{liang2024monitoring}
Weixin Liang, Zachary Izzo, Yaohui Zhang, Haley Lepp, Hancheng Cao, Xuandong
  Zhao, Lingjiao Chen, Haotian Ye, Sheng Liu, Zhi Huang, Daniel~A. McFarland,
  and James~Y. Zou.
\newblock Monitoring {AI}-modified content at scale: A case study on the impact
  of {ChatGPT} on {AI} conference peer reviews.
\newblock In \emph{Proceedings of the 41st International Conference on Machine
  Learning}, volume 235 of \emph{Proceedings of Machine Learning Research},
  pages 29575--29620, 2024.

\bibitem[Shen and Wang(2026)]{shen2026detecting}
Siyuan Shen and Kai Wang.
\newblock Detecting {AI}-generated content in academic peer reviews.
\newblock arXiv:2602.00319, 2026.

\bibitem[Naddaf(2025)]{naddaf2025iclr}
Miryam Naddaf.
\newblock Major {AI} conference flooded with peer reviews written fully by
  {AI}.
\newblock \emph{Nature}, 648:\penalty0 256--257, 2025.
\newblock \doi{10.1038/d41586-025-03506-6}.

\bibitem[Latona et~al.(2024)Latona, Ribeiro, Davidson, Veselovsky, and
  West]{latona2024lottery}
Giuseppe~Russo Latona, Manoel~Horta Ribeiro, Tim~R. Davidson, Veniamin
  Veselovsky, and Robert West.
\newblock The {AI} review lottery: Widespread {AI}-assisted peer reviews boost
  paper scores and acceptance rates.
\newblock arXiv:2405.02150, 2024.

\bibitem[Lin(2026)]{lin2026hidden}
Zhicheng Lin.
\newblock Hidden prompts in manuscripts exploit {AI}-assisted peer review.
\newblock \emph{Communications of the ACM}, 69\penalty0 (7):\penalty0 53--56,
  2026.
\newblock \doi{10.1145/3779116}.

\bibitem[Keuper(2025)]{keuper2025prompt}
Janis Keuper.
\newblock Prompt injection attacks on {LLM} generated reviews of scientific
  publications.
\newblock arXiv:2509.10248, 2025.

\bibitem[{ICLR 2026 Program Chairs}(2026)]{iclr2026retrospective}
{ICLR 2026 Program Chairs}.
\newblock A retrospective on the {ICLR} 2026 review process.
\newblock ICLR Blog, March 2026.
\newblock URL \url{https://blog.iclr.cc/2026/03/31/a-retrospective-on-the}.
\newblock 31 March 2026.

\bibitem[Buffett(2026)]{buffett2026auditscience}
Marcus Buffett.
\newblock {Audit Science}: Reproducible automated post-publication review.
\newblock \url{https://audit.science}, 2026.
\newblock Homepage and methodology page, accessed 28 December 2026. Counts are
  live and change daily.

\bibitem[Mast et~al.(2026{\natexlab{a}})Mast, Wosen, and Oza]{mast2026sleuths}
Jason Mast, Jonathan Wosen, and Anil Oza.
\newblock Sleuths sicced {AI} on a million papers. {Now}, a {Nobel} laureate's
  work is in question.
\newblock STAT, December 2026{\natexlab{a}}.
\newblock URL
  \url{https://www.statnews.com/2026/12/14/science-sleuths-using-ai-flag-nobel-winner-david-baker-paper/}.
\newblock 14 December 2026.

\bibitem[Mast et~al.(2026{\natexlab{b}})Mast, Oza, and
  Wosen]{mast2026witchhunt}
Jason Mast, Anil Oza, and Jonathan Wosen.
\newblock Truth-squadding or smearing? {Experts} see a `witch hunt' in {AI}
  scientific sleuthing.
\newblock STAT, December 2026{\natexlab{b}}.
\newblock URL
  \url{https://www.statnews.com/2026/12/17/ai-sleuths-academic-fraud-scientists-push-back-blacklight-metascience-observatory/}.
\newblock 17 December 2026.

\bibitem[Florko(2026)]{florko2026greataudit}
Nicholas Florko.
\newblock Science critics have seized on the `{Great AI Audit}' of research
  papers to sow public doubt.
\newblock STAT, December 2026.
\newblock URL
  \url{https://www.statnews.com/2026/12/21/great-ai-audit-science-skeptics-exploit-findings-fuel-skepticism/}.
\newblock 21 December 2026.

\bibitem[Bartley(1984)]{bartley1984}
W.~W. Bartley, III.
\newblock \emph{The Retreat to Commitment}.
\newblock Open Court, La Salle, IL, 2nd, revised and enlarged edition, 1984.
\newblock First edition: Knopf, New York, 1962.

\bibitem[Popper(2002)]{popper2002}
Karl Popper.
\newblock \emph{Conjectures and Refutations: The Growth of Scientific
  Knowledge}.
\newblock Routledge Classics. Routledge, London, 2002.
\newblock ISBN 978-0-415-28594-0.
\newblock First published 1963.

\bibitem[Thornton(2026)]{sep_popper}
Stephen Thornton.
\newblock Karl popper.
\newblock In Edward~N. Zalta, editor, \emph{The Stanford Encyclopedia of
  Philosophy}. Metaphysics Research Lab, Stanford University, 2026.
\newblock URL \url{https://plato.stanford.edu/entries/popper/}.
\newblock Substantive revision 31 July 2026. Accessed 2026-12-19.

\bibitem[London et~al.(2026{\natexlab{a}})London, Husken, Nwachukwu, Ferrus,
  and Foucoin]{London:2026khd}
Lionel London, Stef J.~B. Husken, Davina Nwachukwu, Melize Ferrus, and Michelle
  Foucoin.
\newblock {Spatial projection of Kerr quasinormal modes from numerical data}.
\newblock 12 2026{\natexlab{a}}.

\bibitem[London et~al.(2026{\natexlab{b}})London, Minucci, Ferrus, Foucoin,
  Panosso-Macedo, and Vano-Vinuales]{London:2026bpv}
Lionel London, Marica Minucci, Melize Ferrus, Michelle Foucoin, Rodrigo
  Panosso-Macedo, and Alex Vano-Vinuales.
\newblock {Parameterized field regularization for black hole quasinormal
  modes}.
\newblock 12 2026{\natexlab{b}}.

\bibitem[London et~al.(2026{\natexlab{c}})London, Minucci,
  Va{\~n}o-Vi{\~n}uales, Ferrus, Foucoin, and Panosso~Macedo]{London:2026nmz}
Lionel London, Marica Minucci, Alex Va{\~n}o-Vi{\~n}uales, Melize Ferrus,
  Michelle Foucoin, and Rodrigo Panosso~Macedo.
\newblock {Regularizing black hole quasinormal modes from their boundary
  conditions}.
\newblock 12 2026{\natexlab{c}}.

\bibitem[Glazer et~al.(2024)Glazer, Erdil, Besiroglu, et~al.]{glazer2024}
Elliot Glazer, Ege Erdil, Tamay Besiroglu, et~al.
\newblock {FrontierMath}: A benchmark for evaluating advanced mathematical
  reasoning in {AI}, 2024.
\newblock URL \url{https://arxiv.org/abs/2411.04872}.

\bibitem[Besiroglu and Sevilla(2025)]{epoch2025frontiermath}
Tamay Besiroglu and Jaime Sevilla.
\newblock Clarifying the creation and use of the {FrontierMath} benchmark.
\newblock Epoch AI, January 2025.
\newblock URL \url{https://epoch.ai/blog/openai-and-frontiermath}.
\newblock 23 January 2025.

\bibitem[Aaronson(2025)]{aaronson2025qma}
Scott Aaronson.
\newblock The {QMA} singularity.
\newblock Shtetl-Optimized (blog), September 2025.
\newblock URL \url{https://scottaaronson.blog/?p=9183}.
\newblock Accessed 2026-12-19.

\bibitem[Askianakis(2026)]{askianakis2026recombining}
Leonidas Askianakis.
\newblock Recombining earlier mathematics in an {AI}-assisted proof: The
  {Alp\"oge--Claude} {Lean} proof of the {Riemann} hypothesis, 2026.

\bibitem[Collins(2026)]{collins2026techradar}
Benedict Collins.
\newblock `{Please} find {Planet} 9': {A} {PhD} student just used {Claude AI}
  to find a hidden dwarf planet in 12-year-old space data.
\newblock TechRadar, December 2026.
\newblock URL
  \url{https://www.techradar.com/ai-platforms-assistants/please-find-planet-9-a-phd-student-just-used-claude-ai-to-find-a-hidden-dwarf-planet-in-12-year-old-space-data-and-it-made-the-astronomical-discovery-in-under-five-hours}.
\newblock 9 December 2026.

\bibitem[Howell(2026)]{howell2026space}
Elizabeth Howell.
\newblock {Claude AI} discovered a possible dwarf planet hiding in public data
  in just 5 hours.
\newblock Space.com, December 2026.
\newblock URL
  \url{https://www.space.com/astronomy/dwarf-planets/claude-ai-discovered-a-possible-dwarf-planet-hiding-in-public-data-in-just-5-hours}.
\newblock 10 December 2026.

\bibitem[Riley(2026)]{riley2026siliconangle}
Duncan Riley.
\newblock Anthropic launches {Claude Conjectures} biology catalog with up to
  \$100{M} in grants.
\newblock SiliconANGLE, December 2026.
\newblock URL
  \url{https://siliconangle.com/2026/12/17/anthropic-launches-claude-conjectures-biology-catalog-with-up-to-100m-in-grants/}.
\newblock 17 December 2026.

\bibitem[Nolan(2026)]{nolan2026fortune}
Beatrice Nolan.
\newblock Anthropic's {AI} agents make tens of thousands of possible biology
  discoveries. {The} company is offering scientists \$100 million to test them.
\newblock Fortune, December 2026.
\newblock URL
  \url{https://fortune.com/2026/12/17/anthropic-claude-ai-agents-biology-discoveries-conjectures-100-million-grants/}.
\newblock 17 December 2026.

\bibitem[Suchikova and Tsybuliak(2025)]{suchikova2025contribution}
Yana Suchikova and Natalia Tsybuliak.
\newblock {ChatGPT} isn't an author, but a contribution taxonomy is needed.
\newblock \emph{Accountability in Research}, 32\penalty0 (8):\penalty0
  1590--1595, 2025.
\newblock \doi{10.1080/08989621.2024.2405039}.

\bibitem[Theofanos et~al.(2024)Theofanos, Choong, and Jensen]{theofanos2024}
Mary Theofanos, Yee-Yin Choong, and Theodore Jensen.
\newblock {AI} use taxonomy: A human-centered approach.
\newblock NIST Trustworthy and Responsible AI NIST AI 200-1, National Institute
  of Standards and Technology, Gaithersburg, MD, March 2024.

\bibitem[{arXiv}(2023)]{arxiv2023policy}
{arXiv}.
\newblock {arXiv} announces new policy on {ChatGPT} and similar tools.
\newblock arXiv blog, January 2023.
\newblock URL
  \url{https://blog.arxiv.org/2023/01/31/arxiv-announces-new-policy-on-chatgpt-and-similar-tools}.
\newblock Accessed 2026-12-19.

\bibitem[{Nature editorial}(2023)]{nature2023editorial}
{Nature editorial}.
\newblock Tools such as {ChatGPT} threaten transparent science; here are our
  ground rules for their use.
\newblock \emph{Nature}, 613\penalty0 (7945):\penalty0 612, 2023.
\newblock \doi{10.1038/d41586-023-00191-1}.
\newblock DOI to be confirmed on publisher page.

\bibitem[Thorp(2023)]{thorp2023}
H.~Holden Thorp.
\newblock {ChatGPT} is fun, but not an author.
\newblock \emph{Science}, 379\penalty0 (6630):\penalty0 313, 2023.
\newblock \doi{10.1126/science.adg7879}.

\bibitem[{International Committee of Medical Journal Editors}(2023)]{icmje}
{International Committee of Medical Journal Editors}.
\newblock Defining the role of authors and contributors.
\newblock ICMJE Recommendations, 2023.
\newblock URL
  \url{https://icmje.acponline.org/recommendations/browse/roles-and-responsibilities/defining-the-role-of-authors-and-contributors.html}.
\newblock AI provisions added May 2023. Accessed 2026-12-19.

\bibitem[{Committee on Publication Ethics}(2023)]{cope2023}
{Committee on Publication Ethics}.
\newblock Authorship and {AI} tools.
\newblock COPE position statement, February 2023.
\newblock URL
  \url{https://publicationethics.org/cope-position-statements/ai-author}.
\newblock Primary page not machine-verifiable (403); verify manually. Accessed
  2026-12-19.

\bibitem[McNutt et~al.(2018)McNutt, Bradford, Drazen, Hanson, Howard, Jamieson,
  Kiermer, Marcus, Pope, Schekman, Swaminathan, Stang, and Verma]{mcnutt2018}
Marcia~K. McNutt, Monica Bradford, Jeffrey~M. Drazen, Brooks Hanson, Bob
  Howard, Kathleen~Hall Jamieson, V{\'e}ronique Kiermer, Emilie Marcus,
  Barbara~Kline Pope, Randy Schekman, Sowmya Swaminathan, Peter~J. Stang, and
  Inder~M. Verma.
\newblock Transparency in authors' contributions and responsibilities to
  promote integrity in scientific publication.
\newblock \emph{Proceedings of the National Academy of Sciences}, 115\penalty0
  (11):\penalty0 2557--2560, 2018.
\newblock \doi{10.1073/pnas.1715374115}.

\bibitem[Abbott et~al.(2016)]{abbott2016gw150914}
B.~P. Abbott et~al.
\newblock Observation of gravitational waves from a binary black hole merger.
\newblock \emph{Physical Review Letters}, 116\penalty0 (6):\penalty0 061102,
  2016.
\newblock \doi{10.1103/PhysRevLett.116.061102}.
\newblock Author list of over 1000 members of the LIGO Scientific Collaboration
  and Virgo Collaboration.

\bibitem[Aad et~al.(2012)]{atlas2012higgs}
G.~Aad et~al.
\newblock Observation of a new particle in the search for the {Standard Model}
  {Higgs} boson with the {ATLAS} detector at the {LHC}.
\newblock \emph{Physics Letters B}, 716\penalty0 (1):\penalty0 1--29, 2012.
\newblock \doi{10.1016/j.physletb.2012.08.020}.

\bibitem[Chatrchyan et~al.(2012)]{cms2012higgs}
S.~Chatrchyan et~al.
\newblock Observation of a new boson at a mass of 125 {GeV} with the {CMS}
  experiment at the {LHC}.
\newblock \emph{Physics Letters B}, 716\penalty0 (1):\penalty0 30--61, 2012.
\newblock \doi{10.1016/j.physletb.2012.08.021}.

\bibitem[Bacon et~al.(2020)]{ska2020redbook}
D.~J. Bacon et~al.
\newblock Cosmology with phase 1 of the {Square Kilometre Array} {Red Book}
  2018: Technical specifications and performance forecasts.
\newblock \emph{Publications of the Astronomical Society of Australia},
  37:\penalty0 e007, 2020.
\newblock \doi{10.1017/pasa.2019.51}.

\bibitem[Aad et~al.(2015)]{atlascms2015higgsmass}
G.~Aad et~al.
\newblock Combined measurement of the {Higgs} boson mass in $pp$ collisions at
  $\sqrt{s}=7$ and 8~{TeV} with the {ATLAS} and {CMS} experiments.
\newblock \emph{Physical Review Letters}, 114\penalty0 (19):\penalty0 191803,
  2015.
\newblock \doi{10.1103/PhysRevLett.114.191803}.
\newblock Author list of over 5000 members of the ATLAS and CMS Collaborations.

\bibitem[Resnik and Hosseini(2026)]{resnik2026disclosure}
David~B. Resnik and Mohammad Hosseini.
\newblock Disclosing artificial intelligence use in scientific research and
  publication: When should disclosure be mandatory, optional, or unnecessary?
\newblock \emph{Accountability in Research}, 33\penalty0 (2):\penalty0 2481949,
  2026.
\newblock \doi{10.1080/08989621.2025.2481949}.

\bibitem[Koblischke(2026)]{koblischke2026dwarf}
Nolan Koblischke.
\newblock Using {Claude} to find a new dwarf planet candidate in public
  telescope data.
\newblock Anthropic, December 2026.
\newblock URL
  \url{https://www.anthropic.com/research/new-dwarf-planet-hidden-in-public-data}.
\newblock 8 December 2026.

\bibitem[Takamatsu et~al.(2026)Takamatsu, Murakami, Matsumoto, Akiyama,
  Matsumoto, and Kunida]{takamatsu2026pruned}
Kunihiko Takamatsu, Katsuhiko Murakami, Sayaka Matsumoto, Tomohiro Akiyama,
  Shimpei Matsumoto, and Katsuyuki Kunida.
\newblock Pruned or rewritten? tracing declarations across three versions of a
  17-million-line {Lean} proof of the {Riemann} hypothesis, 2026.

\bibitem[Hassanat(2026)]{hassanat2026atlas}
Ahmad Hassanat.
\newblock The {Riemann} proof atlas: organising a distributed human audit of a
  {Lean} 4 development that targets {Mathlib}'s {Riemann} hypothesis, 2026.

\bibitem[London(2026)]{london_grforeveryone}
Lionel London.
\newblock General relativity for everyone.
\newblock Textbook in preparation (draft of 14 December 2026), King's College
  London, 2026.

\bibitem[Bastani et~al.(2025)Bastani, Bastani, Sungu, Ge, Kabak{\c{c}}{\i}, and
  Mariman]{Bastani2025}
Hamsa Bastani, Osbert Bastani, Alp Sungu, Haosen Ge, {\"O}zge Kabak{\c{c}}{\i},
  and Rei Mariman.
\newblock Generative {AI} without guardrails can harm learning: Evidence from
  high school mathematics.
\newblock \emph{Proceedings of the National Academy of Sciences}, 122\penalty0
  (26):\penalty0 e2422633122, 2025.
\newblock \doi{10.1073/pnas.2422633122}.
\newblock URL \url{https://papers.ssrn.com/abstract=4895486}.

\bibitem[Lehmann et~al.(2025)Lehmann, Cornelius, and Sting]{Lehmann2025}
Matthias Lehmann, Philipp~B. Cornelius, and Fabian~J. Sting.
\newblock {AI} meets the classroom: When do large language models harm
  learning?, 2025.
\newblock URL \url{https://arxiv.org/abs/2409.09047}.

\bibitem[Kestin et~al.(2025)Kestin, Miller, Klales, Milbourne, and
  Ponti]{Kestin2025}
Greg Kestin, Kelly Miller, Anna Klales, Timothy Milbourne, and Gregorio Ponti.
\newblock {AI} tutoring outperforms in-class active learning: An {RCT}
  introducing a novel research-based design in an authentic educational
  setting.
\newblock \emph{Scientific Reports}, 15:\penalty0 17458, 2025.
\newblock \doi{10.1038/s41598-025-97652-6}.
\newblock URL \url{https://pmc.ncbi.nlm.nih.gov/articles/PMC12179260/}.

\bibitem[Kosmyna et~al.(2025)Kosmyna, Hauptmann, Yuan, Situ, Liao, Beresnitzky,
  Braunstein, and Maes]{Kosmyna2025}
Nataliya Kosmyna, Eugene Hauptmann, Ye~Tong Yuan, Jessica Situ, Xian-Hao Liao,
  Ashly~Vivian Beresnitzky, Iris Braunstein, and Pattie Maes.
\newblock Your brain on {ChatGPT}: Accumulation of cognitive debt when using an
  {AI} assistant for essay writing task, 2025.
\newblock URL \url{https://arxiv.org/abs/2506.08872}.

\bibitem[Bjork and Bjork(2011)]{Bjork2011}
Elizabeth~L. Bjork and Robert~A. Bjork.
\newblock Making things hard on yourself, but in a good way: Creating desirable
  difficulties to enhance learning.
\newblock In Morton~Ann Gernsbacher et~al., editors, \emph{Psychology and the
  Real World: Essays Illustrating Fundamental Contributions to Society}, pages
  56--64. Worth Publishers, New York, 2011.
\newblock URL
  \url{https://bjorklab.psych.ucla.edu/wp-content/uploads/sites/13/2016/04/EBjork_RBjork_2011.pdf}.
\newblock Accessed 2026-12-19.

\bibitem[Fyfe and Nathan(2019)]{FyfeNathan2019}
Emily~R. Fyfe and Mitchell~J. Nathan.
\newblock Making ``concreteness fading'' more concrete as a theory of
  instruction for promoting transfer.
\newblock \emph{Educational Review}, 71\penalty0 (4):\penalty0 403--422, 2019.
\newblock \doi{10.1080/00131911.2018.1424116}.
\newblock URL
  \url{https://scholarworks.iu.edu/dspace/items/f1ea5994-0d9f-4215-abec-152a03149277}.

\bibitem[Larkin(2014)]{Larkin2014}
Teresa~L. Larkin.
\newblock The student conference: A model of authentic assessment.
\newblock \emph{International Journal of Engineering Pedagogy (iJEP)},
  4\penalty0 (2):\penalty0 36--46, 2014.
\newblock \doi{10.3991/ijep.v4i2.3445}.
\newblock URL
  \url{https://online-journals.org/index.php/i-jep/article/view/3445}.

\bibitem[Joughin(1998)]{Joughin1998}
Gordon Joughin.
\newblock Dimensions of oral assessment.
\newblock \emph{Assessment \& Evaluation in Higher Education}, 23\penalty0
  (4):\penalty0 367--378, 1998.
\newblock \doi{10.1080/0260293980230404}.

\bibitem[Huxham et~al.(2012)Huxham, Campbell, and Westwood]{Huxham2012}
Mark Huxham, Fiona Campbell, and Jenny Westwood.
\newblock Oral versus written assessments: A test of student performance and
  attitudes.
\newblock \emph{Assessment \& Evaluation in Higher Education}, 37\penalty0
  (1):\penalty0 125--136, 2012.
\newblock \doi{10.1080/02602938.2010.515012}.
\newblock URL
  \url{https://napier-repository.worktribe.com/output/436445/oral-versus-written-assessments-a-test-of-student-performance-and-attitudes}.

\bibitem[{UK Research and Innovation}(2024)]{ukri2024genai}
{UK Research and Innovation}.
\newblock Use of generative artificial intelligence in application preparation
  and assessment.
\newblock UKRI policy, September 2024.
\newblock URL
  \url{https://www.ukri.org/publications/generative-artificial-intelligence-in-application-and-assessment-policy/use-of-generative-artificial-intelligence-in-application-preparation-and-assessment/}.
\newblock 23 September 2024.

\bibitem[Jones(2026{\natexlab{a}})]{jones2026cranealarm}
Frances Jones.
\newblock {AI}-only research grant rejection in {UKRI}-funded call sparks
  alarm.
\newblock Times Higher Education, September 2026{\natexlab{a}}.
\newblock URL \url{https://www.timeshighereducation.com/node/745176}.
\newblock 25 September 2026.

\bibitem[Jones(2026{\natexlab{b}})]{jones2026cranereassess}
Frances Jones.
\newblock Grant proposals rejected by `{AI} triage' to be reassessed.
\newblock Times Higher Education, October 2026{\natexlab{b}}.
\newblock URL
  \url{https://www.timeshighereducation.com/news/grant-proposals-rejected-ai-triage-be-reassessed}.
\newblock 5 October 2026.

\bibitem[{UK Research and Innovation}(2026)]{ukri2026modernises}
{UK Research and Innovation}.
\newblock {UKRI} modernises grant assessment for the age of {AI}.
\newblock UKRI news, September 2026.
\newblock URL
  \url{https://www.ukri.org/news/ukri-modernises-grant-assessment-for-the-age-of-ai/}.
\newblock 10 September 2026.

\bibitem[Hyde et~al.(2023)Hyde, Chodacki, and Shannon]{hyde2023}
Adam Hyde, John Chodacki, and Paul Shannon.
\newblock An initial scholarly {AI} taxonomy.
\newblock Upstream (FORCE11 blog), April 2023.
\newblock Blog post, not peer reviewed.

\bibitem[Schilke and Reimann(2025)]{schilke2025transparency}
Oliver Schilke and Martin Reimann.
\newblock The transparency dilemma: How {AI} disclosure erodes trust.
\newblock \emph{Organizational Behavior and Human Decision Processes},
  188:\penalty0 104405, 2025.
\newblock \doi{10.1016/j.obhdp.2025.104405}.

\bibitem[Niszczota and Conway(2023)]{niszczota2023judgements}
Pawe{\l} Niszczota and Paul Conway.
\newblock Judgements of research co-created by generative {AI}: Experimental
  evidence.
\newblock \emph{Economics and Business Review}, 9\penalty0 (2):\penalty0
  101--114, 2023.
\newblock \doi{10.18559/ebr.2023.2.744}.

\bibitem[Amodei(2024)]{amodei2024}
Dario Amodei.
\newblock Machines of loving grace: How {AI} could transform the world for the
  better.
\newblock Essay, 2024.
\newblock URL \url{https://darioamodei.com/machines-of-loving-grace}.

\bibitem[Habermas(1989)]{habermas1989}
J{\"u}rgen Habermas.
\newblock \emph{The Structural Transformation of the Public Sphere: An Inquiry
  into a Category of Bourgeois Society}.
\newblock MIT Press, Cambridge, MA, 1989.
\newblock First published in German in 1962.

\bibitem[Andrew(1996)]{andrew1996}
Donna~T. Andrew.
\newblock Popular culture and public debate: {London} 1780.
\newblock \emph{The Historical Journal}, 39\penalty0 (2):\penalty0 405--423,
  1996.
\newblock \doi{10.1017/S0018246X00020306}.

\bibitem[Thale(1989)]{thale1989}
Mary Thale.
\newblock London debating societies in the 1790s.
\newblock \emph{The Historical Journal}, 32\penalty0 (1):\penalty0 57--86,
  1989.
\newblock URL
  \url{https://www.cambridge.org/core/journals/historical-journal/article/london-debating-societies-in-the-1790s/352D109F939A107A7A354D3F3DB44678}.

\bibitem[Brown(1970)]{brown1970}
Richard~D. Brown.
\newblock \emph{Revolutionary Politics in {Massachusetts}: The {Boston}
  Committee of Correspondence and the Towns, 1772--1774}.
\newblock Harvard University Press, Cambridge, MA, 1970.

\bibitem[Ray(2005)]{ray2005}
Angela~G. Ray.
\newblock \emph{The Lyceum and Public Culture in the Nineteenth-Century {United
  States}}.
\newblock Rhetoric and Public Affairs. Michigan State University Press, East
  Lansing, 2005.
\newblock URL \url{https://hdl.handle.net/2027/heb09324.0001.001}.

\bibitem[Small et~al.(2021)Small, Bjorkegren, Erkkil{\"a}, Shaw, and
  Megill]{small2021polis}
Christopher Small, Michael Bjorkegren, Timo Erkkil{\"a}, Lynette Shaw, and
  Colin Megill.
\newblock Polis: Scaling deliberation by mapping high dimensional opinion
  spaces.
\newblock \emph{Recerca. Revista de Pensament i An{\`a}lisi}, 26\penalty0
  (2):\penalty0 1--26, 2021.
\newblock \doi{10.6035/recerca.5516}.

\bibitem[Huang et~al.(2024)Huang, Siddarth, Lovitt, Liao, Durmus, Tamkin, and
  Ganguli]{huang2024ccai}
Saffron Huang, Divya Siddarth, Liane Lovitt, Thomas~I. Liao, Esin Durmus, Alex
  Tamkin, and Deep Ganguli.
\newblock Collective constitutional {AI}: Aligning a language model with public
  input.
\newblock In \emph{Proceedings of the 2024 ACM Conference on Fairness,
  Accountability, and Transparency}, pages 1395--1417, 2024.
\newblock \doi{10.1145/3630106.3658979}.

\bibitem[Farrell et~al.(2019)Farrell, Suiter, and
  Harris]{farrell2019systematizing}
David~M. Farrell, Jane Suiter, and Clodagh Harris.
\newblock `systematizing' constitutional deliberation: The 2016--18 citizens'
  assembly in {Ireland}.
\newblock \emph{Irish Political Studies}, 34\penalty0 (1):\penalty0 113--123,
  2019.
\newblock \doi{10.1080/07907184.2018.1534832}.

\bibitem[Licklider(1960)]{licklider1960}
J.~C.~R. Licklider.
\newblock Man-computer symbiosis.
\newblock \emph{IRE Transactions on Human Factors in Electronics},
  HFE-1\penalty0 (1):\penalty0 4--11, March 1960.
\newblock \doi{10.1109/THFE2.1960.4503259}.

\bibitem[Engelbart(1962)]{engelbart1962}
D.~C. Engelbart.
\newblock Augmenting human intellect: A conceptual framework.
\newblock Summary Report AFOSR-3223, Stanford Research Institute, Menlo Park,
  CA, October 1962.
\newblock URL
  \url{https://www.dougengelbart.org/pubs/papers/scanned/Doug_Engelbart-AugmentingHumanIntellect.pdf}.
\newblock Prepared for the Director of Information Sciences, Air Force Office
  of Scientific Research, Contract AF 49(638)-1024; SRI Project No.~3578.

\bibitem[Kaifosh et~al.(2025)Kaifosh, Reardon, and {CTRL-labs at Reality
  Labs}]{kaifosh2025}
Patrick Kaifosh, Thomas~R. Reardon, and {CTRL-labs at Reality Labs}.
\newblock A generic non-invasive neuromotor interface for human-computer
  interaction.
\newblock \emph{Nature}, 645\penalty0 (8081):\penalty0 702--711, 2025.
\newblock \doi{10.1038/s41586-025-09255-w}.
\newblock Published online 23 July 2025.

\bibitem[Vidal(1973)]{vidal1973}
J.~J. Vidal.
\newblock Toward direct brain-computer communication.
\newblock \emph{Annual Review of Biophysics and Bioengineering}, 2\penalty0
  (1):\penalty0 157--180, 1973.
\newblock \doi{10.1146/annurev.bb.02.060173.001105}.

\bibitem[Wolpaw et~al.(2002)Wolpaw, Birbaumer, McFarland, Pfurtscheller, and
  Vaughan]{wolpaw2002}
Jonathan~R. Wolpaw, Niels Birbaumer, Dennis~J. McFarland, Gert Pfurtscheller,
  and Theresa~M. Vaughan.
\newblock Brain--computer interfaces for communication and control.
\newblock \emph{Clinical Neurophysiology}, 113\penalty0 (6):\penalty0 767--791,
  2002.
\newblock \doi{10.1016/S1388-2457(02)00057-3}.

\bibitem[Hochberg et~al.(2006)Hochberg, Serruya, Friehs, Mukand, Saleh, Caplan,
  Branner, Chen, Penn, and Donoghue]{hochberg2006}
Leigh~R. Hochberg, Mijail~D. Serruya, Gerhard~M. Friehs, Jon~A. Mukand, Maryam
  Saleh, Abraham~H. Caplan, Almut Branner, David Chen, Richard~D. Penn, and
  John~P. Donoghue.
\newblock Neuronal ensemble control of prosthetic devices by a human with
  tetraplegia.
\newblock \emph{Nature}, 442\penalty0 (7099):\penalty0 164--171, 2006.
\newblock \doi{10.1038/nature04970}.

\bibitem[Willett et~al.(2021)Willett, Avansino, Hochberg, Henderson, and
  Shenoy]{willett2021}
Francis~R. Willett, Donald~T. Avansino, Leigh~R. Hochberg, Jaimie~M. Henderson,
  and Krishna~V. Shenoy.
\newblock High-performance brain-to-text communication via handwriting.
\newblock \emph{Nature}, 593\penalty0 (7858):\penalty0 249--254, 2021.
\newblock \doi{10.1038/s41586-021-03506-2}.

\bibitem[Willett et~al.(2023)Willett, Kunz, Fan, Avansino, Wilson, Choi,
  Kamdar, Glasser, Hochberg, Druckmann, Shenoy, and Henderson]{willett2023}
Francis~R. Willett, Erin~M. Kunz, Chaofei Fan, Donald~T. Avansino, Guy~H.
  Wilson, Eun~Young Choi, Foram Kamdar, Matthew~F. Glasser, Leigh~R. Hochberg,
  Shaul Druckmann, Krishna~V. Shenoy, and Jaimie~M. Henderson.
\newblock A high-performance speech neuroprosthesis.
\newblock \emph{Nature}, 620\penalty0 (7976):\penalty0 1031--1036, 2023.
\newblock \doi{10.1038/s41586-023-06377-x}.

\bibitem[Patrick-Krueger et~al.(2025)Patrick-Krueger, Burkhart, and
  Contreras-Vidal]{patrickkrueger2025state}
K.~Michelle Patrick-Krueger, Ian Burkhart, and Jose~L. Contreras-Vidal.
\newblock The state of clinical trials of implantable brain--computer
  interfaces.
\newblock \emph{Nature Reviews Bioengineering}, 3\penalty0 (1):\penalty0
  50--67, 2025.
\newblock \doi{10.1038/s44222-024-00239-5}.
\newblock Published online 20 September 2024.

\bibitem[Hamzelou(2026)]{hamzelou2026trials}
Jessica Hamzelou.
\newblock Brain-computer interface trials are taking off.
\newblock MIT Technology Review, June 2026.
\newblock URL
  \url{https://www.technologyreview.com/2026/06/19/1139270/brain-computer-interface-trials-are-taking-off/}.
\newblock 19 June 2026.

\bibitem[Zeff(2025)]{zeff2025neuralink}
Maxwell Zeff.
\newblock Elon {Musk}'s {Neuralink} closes a \$650{M} {Series E}.
\newblock TechCrunch, June 2025.
\newblock URL
  \url{https://techcrunch.com/2025/06/02/elon-musks-neuralink-closes-a-650m-series-e/}.
\newblock 2 June 2025.

\bibitem[Bellan(2026)]{bellan2026merge}
Rebecca Bellan.
\newblock {OpenAI} invests in {Sam Altman}'s brain computer interface startup
  {Merge Labs}.
\newblock TechCrunch, January 2026.
\newblock URL
  \url{https://techcrunch.com/2026/01/15/openai-invests-in-sam-altmans-brain-computer-interface-startup-merge-labs/}.
\newblock 15 January 2026.

\bibitem[Dina(2026)]{dina2026precision}
Cristian Dina.
\newblock Precision {Neuroscience} raises \$250m at a \$1bn valuation, {NYT}
  reports.
\newblock TNW, September 2026.
\newblock URL
  \url{https://thenextweb.com/news/precision-neuroscience-250m-series-d-1bn-valuation-ackman}.
\newblock 24 September 2026.

\bibitem[{Ministry of Industry and Information Technology and six other
  ministries}(2025)]{miit2025bci}
{Ministry of Industry and Information Technology and six other ministries}.
\newblock Implementation opinions of seven ministries on promoting the
  innovative development of the brain-computer interface industry.
\newblock MIIT (2025) Document No.~164; English translation by the Center for
  Security and Emerging Technology (CSET), 18 December 2025, 2025.
\newblock URL
  \url{https://cset.georgetown.edu/publication/china-bci-implementation-opinions/}.
\newblock Chinese original:
  \url{https://www.gov.cn/zhengce/zhengceku/202508/content_7035603.htm}, dated
  23 July 2025.

\bibitem[Tong(2026)]{tong2026neuracle}
Amber Tong.
\newblock China approves first brain implant for commercial use.
\newblock Bloomberg, March 2026.
\newblock URL
  \url{https://www.bloomberg.com/news/articles/2026-03-13/china-approves-first-brain-implant-for-commercial-use}.
\newblock 13 March 2026.

\end{thebibliography}

\end{document}